\documentclass[aps,prb,reprint,superscriptaddress,longbibliography]{revtex4-2}
\usepackage[T1]{fontenc}
\usepackage[utf8]{inputenc}
\usepackage{amsmath,amssymb,bm}
\usepackage{microtype}
\usepackage[colorlinks=true,linkcolor=blue,citecolor=blue,urlcolor=blue]{hyperref}
\usepackage{graphicx}
\usepackage{xcolor}
\colorlet{paperGreen}{green!45!black}
\DeclareMathAlphabet{\mathpzc}{OT1}{pzc}{m}{it}
\newcommand{\Ef}{\mathpzc{E}}
\usepackage{lettrine}
\usepackage{tikz}
\usetikzlibrary{positioning,arrows.meta,calc}

\begin{document}
\title{Electric-field control of terahertz ferrons in NbOI$_2$ through a borrowed dipole}

\author{J. W. González}
\email[Corresponding author: ]{jhon.gonzalez@uantof.cl}
\affiliation{Departamento de Física, Universidad de Antofagasta, Av. Angamos 601, Casilla 170, Antofagasta, Chile}

\author{A. M. León}
\email[Corresponding author: ]{andrea.leon@uchile.cl}
\affiliation{Departamento de Física, Facultad de Ciencias, Universidad de Chile, Casilla 653, Santiago, Chile.}

\begin{abstract}
Ferrons, the quanta of polarization waves in ferroelectrics, carry electric dipoles
that make their energy tunable by a static field. In NbOI$_2$, coherent ferron
emission keeps its frequency after polarization switching, which leaves the
magnitude and origin of the ferron dipole open. Using first-principles calculations
under finite electric fields, we compute the excitation dipole of every phonon of bulk
NbOI$_2$. The ferron carries 0.05~$e$\AA, one tenth of the dipole of the Nb-O
stretching modes, and borrows about two thirds of its structural part from anharmonic
coupling to the stiff Nb-O stretching coordinate rather than from its own soft-mode
anharmonicity. Its antipolar partner, inactive in the infrared along the polar axis,
carries a nearly equal dipole, so the dipole follows the coupling to the Nb-O bond and
not the infrared activity. The unchanged frequency after switching follows from
inversion symmetry alone, whereas a field applied to a prepoled domain shifts the
ferron by 12~GHz per 100~kV\,cm$^{-1}$ at fixed strain, and the converse piezoelectric
strain of a free flake adds 50--96\% with the same sign. In thin flakes, this changes the terahertz
reflectance by a few parts per thousand per 10~kV\,cm$^{-1}$ and the far-infrared
reflectance of the Nb-O band by up to 2\%, which provides a direct test of the
mechanism and an optical readout of the ferroelectric state.
\end{abstract}

\maketitle

\section{Introduction}
\label{sec:intro}

\lettrine[
    lines=2,
    lhang=0,
    findent=0pt,
    nindent=0.1em
]{\textcolor{black!45!black}{\bfseries F}}{\normalfont\lowercase{erroelectric}}
materials host collective polarization excitations whose quanta carry electric
dipoles. Bauer and coworkers named these quanta ferrons and showed that, because each
excitation carries a dipole, a static field shifts its energy and couples heat and
polarization transport~\cite{Bauer2021,Tang2022}. Ferrons are thus the electric
counterparts of magnons: both are collective excitations of an ordered state, and the
chirality and transport of magnons are now resolved from first
principles~\cite{Smejkal2023,Gonzalez2026AgF2,Leon2026CuF2}. The two differ in the
nature of the order and in their dynamics. In displacive ferroelectrics, the ferron
that modulates the magnitude of the polarization is the soft polar
phonon~\cite{Cochran1960}, a lattice vibration at terahertz frequencies. The dipole
carried by each ferron underlies proposals to steer terahertz signals and heat and
polarization currents with a gate voltage~\cite{Bauer2021,Tang2022}, to move domain
walls with ferron currents~\cite{Yang2026DW} and to generate transverse currents of
polarization and angular momentum~\cite{BustamanteLopez2026,YeYu2026}, as for magnons in
anisotropic two-dimensional magnets~\cite{Brevis2026Ti2C}. Experiments now probe ferrons
through field-dependent phonon spectra and thermal conductivity~\cite{Wooten2023},
electrically switchable nonlocal transport~\cite{Shen2025} and electron energy-loss
spectra that distinguish ferrons polarized parallel and perpendicular to the
polarization~\cite{Manna2026}.

The van der Waals ferroelectric NbOI$_2$ has enabled direct experimental studies of
ferrons. It combines an in-plane polarization along the Nb-O chains with a strong and
anisotropic nonlinear optical
response~\cite{Jia2019,Abdelwahab2022,Huang2025,Lee2026HHG}, and first-principles
calculations trace its polar instability to the Nb-O bonding channel~\cite{Dansou2026}.
Choe et al. observed narrowband coherent emission at 3.13~THz and the propagation of
the corresponding wavepackets along the polar axis, with velocities that increase with
flake thickness~\cite{Choe2026}, and intense terahertz driving upconverts this ferron
to a 7.0~THz optical phonon through anharmonic coupling between the two
modes~\cite{Subedi2026}. Electrical switching reverses both responses in a
non-volatile way~\cite{Zhang2026,Subedi2026} without changing the ferron
frequency~\cite{Zhang2026}. The unchanged frequency, however, does not determine the
ferron dipole, whose magnitude and experimental signatures remain unknown.

These studies connect the ferron with the ferroelectric soft mode and show that lattice
anharmonicity shapes its dynamics. The dipole carried by an individual ferron,
$p=-\partial(\hbar\omega)/\partial\Ef$, is distinct from the mode effective charge that
determines its infrared activity. Phenomenological descriptions relate the dipole of
ferrons that modulate the magnitude of the polarization to the anharmonicity of the
ferroelectric free energy, treating the polarization as a single order
parameter~\cite{Tang2022,Yaniv2026}. At the microscopic level, however, the field
dependence of a phonon frequency may arise from the self-anharmonicity of the mode,
from its anharmonic coupling to other lattice coordinates and from the nonlinear
dependence of the polarization on the atomic displacements, contributions that a single
order parameter does not separate. First-principles calculations have recently shown
that lattice excitations can carry finite polarization and magnetization, using
LiNbO$_3$ as an example~\cite{Pols2026}. In NbOI$_2$, the magnitude of the ferron
dipole, the relative importance of these contributions and the comparison with the
dipoles of other lattice excitations remain open questions.

\begin{figure*}[t]
\centering
\includegraphics[width=0.95\textwidth]{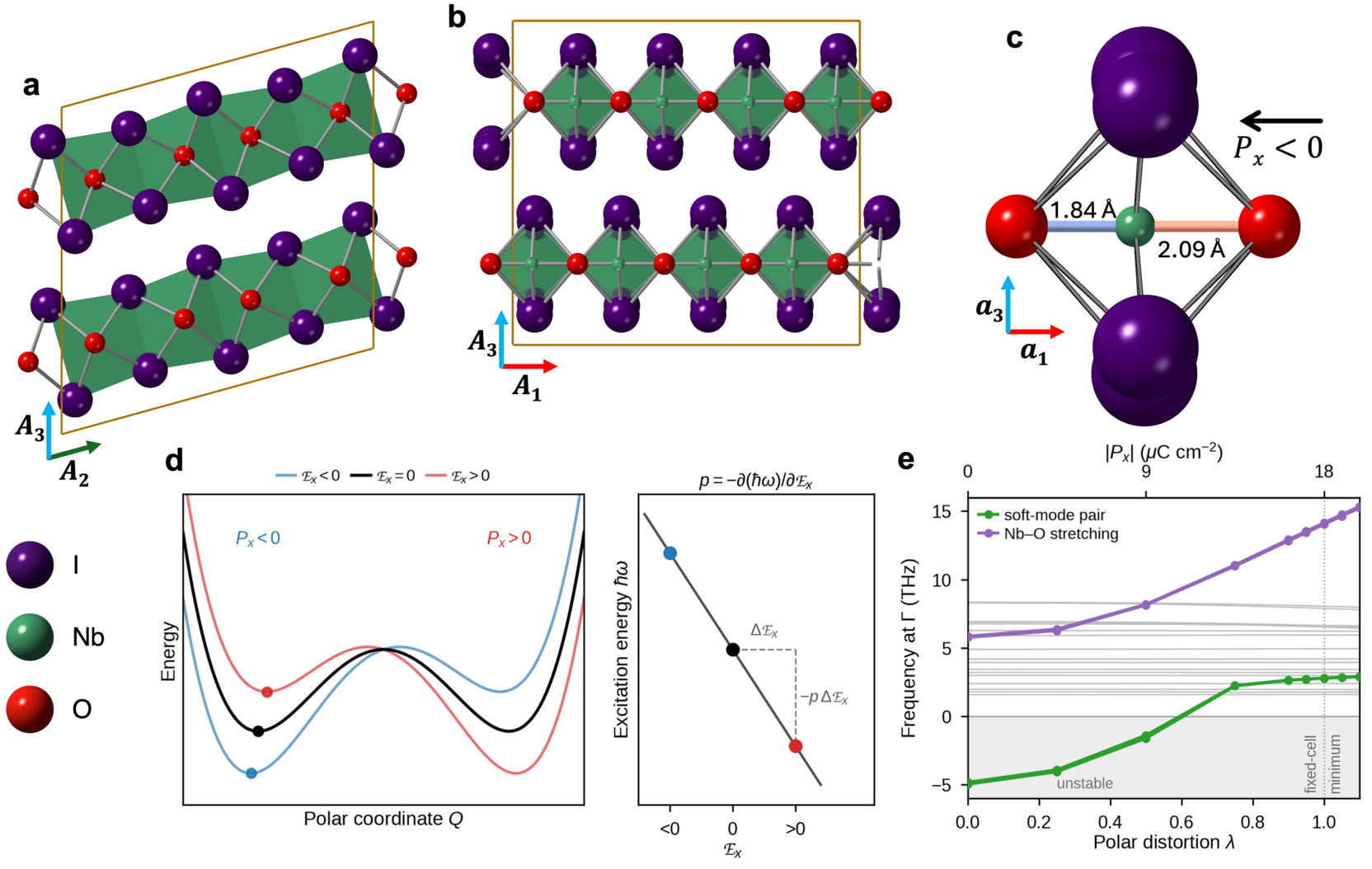}
\caption{
\textbf{{Structure, polar distortion and excitation dipole of
bulk NbOI$_2$.}}
\textbf{a,b}, 128-atom supercell viewed along $\mathbf A_1$ (\textbf{a}) and
$\mathbf A_2$ (\textbf{b}), with $\mathbf A_1=4\mathbf a_1$, $\mathbf A_2=2\mathbf a_2$
and $\mathbf A_3=2\mathbf a_3-\mathbf a_1$; I, Nb and O in purple, green and red.
\textbf{c}, Nb coordination with the short and long Nb-O bonds; the arrow marks
$P_x<0$.
\textbf{d}, Schematic polar potential and excitation energy under a field; the slope
defines the excitation dipole [Eq.~\eqref{eq:excitation_dipole}].
\textbf{e}, Analytic-$\Gamma$ frequencies along the fixed-cell polar path
[Eq.~\eqref{eq:polar_path}], with the soft-mode (green) and Nb-O stretching (purple)
pairs; negative values denote imaginary frequencies. The dotted line marks $\lambda=1$,
and the upper axis gives the Berry-phase $|P_x|$.
}
\label{fig:structure}
\end{figure*}

Here we compute the dipole of every phonon of bulk NbOI$_2$ at fixed strain, relaxing
the structure under homogeneous fields with the Berry-phase electric enthalpy and
following each branch across fields, and we compute the strain derivatives that set
the response of a free flake. The ferron carries 0.05~$e$\AA, one tenth of the
dipole of the Nb-O stretching modes, and borrows about two thirds of its structural
part from anharmonic coupling to the stiff Nb-O stretching coordinate. The Nb-O bond,
which drives the polar instability~\cite{Dansou2026}, therefore also governs the field
response of the soft excitation, beyond the order parameter alone, and the antipolar
partner, inactive in the infrared along the polar axis, carries a nearly equal dipole. Inversion symmetry
alone explains the unchanged frequency after switching, and the small dipole points
to three probes linear in a subcoercive field: the field-modulated coherent emission,
terahertz electroreflectance at the ferron edge, and a larger far-infrared signal at
the Nb-O band.


\section{Results}
\label{sec:results}

\subsection{Soft mode and excitation dipole}
\label{sec:results:structure}

Bulk NbOI$_2$ adopts a layered monoclinic structure (space group $C2$), in which Nb
off-centering produces alternating short (1.84~\AA) and long (2.09~\AA) Nb-O bonds and
a spontaneous polarization along the Nb-O chains~\cite{Huang2025}
(Fig.~\ref{fig:structure}a--c). We take the $x$ axis along this polar direction, the
crystallographic $b$ axis in the setting of Ref.~\cite{Choe2026}; other settings label
it $a$~\cite{ZhangZ2024}. All calculations refer to the domain with
$P_x<0$, so a positive field opposes the spontaneous polarization.

To follow how the low-frequency excitations emerge as inversion symmetry is broken, we
interpolate the atomic positions at fixed lattice vectors between a centrosymmetric
$C2/m$ reference and the ferroelectric $C2$ structure,
\begin{equation}
\mathbf R(\lambda)=\mathbf R_{\mathrm{CS}}
+\lambda(\mathbf R_{\mathrm{FE}}-\mathbf R_{\mathrm{CS}}).
\label{eq:polar_path}
\end{equation}
The centrosymmetric reference is constructed rather than relaxed, so the path is not a
sequence of equilibrium structures (SM Sec.~\ref{sm:path}).

Along this path, two unstable modes associated with polar and antipolar distortions
become stable excitations at 2.77 and 2.80~THz (Fig.~\ref{fig:structure}e). The polar
$A$ mode is the ferron, which we assign to the coherent emission observed at
3.13~THz~\cite{Choe2026}. Its partner is a $B$ excitation of the competing antipolar
order~\cite{Jia2019,Dansou2026}, in which the two Nb atoms move in antiphase along $x$,
so its mode effective charge along the polar axis vanishes. The Nb-O stretching modes
harden from 5.9 to 14.1~THz along the path, which shows how strongly they follow the
polar distortion.

We reserve the term ferron for the excitation of the ferroelectric order parameter,
identified by continuity along the path with the unstable polar mode whose condensation
produces the spontaneous polarization (Fig.~\ref{fig:structure}e). A definition based
on the dipole alone would not single out this excitation: $\Ef_x$ is invariant under
the twofold rotation about the polar axis, so symmetry allows every phonon to carry a
dipole along $x$. We therefore call the other phonons with finite dipoles
dipole-carrying phonons, a narrower use of the term ferron than in
Refs.~\cite{Bauer2021,Tang2022}, where it covers any collective excitation of the
polarization.

The dipole carried by a phonon of branch $m$ at wave vector $\mathbf q$ is the total
field derivative of its energy at zero field~\cite{Tang2022,Wooten2023}
(Fig.~\ref{fig:structure}d). At fixed strain, it separates into structural and direct
contributions,
\begin{align}
p_{\mathbf qm,x}
&=-\hbar\left.
\frac{d\,\omega_{\mathbf qm}(\mathbf R(\Ef_x),\Ef_x)}
{d\Ef_x}\right|_{\Ef_x=0}
=p_{\mathbf qm,x}^{\mathrm{str}}
+p_{\mathbf qm,x}^{\mathrm{dir}},
\label{eq:excitation_dipole}\\
p_{\mathbf qm,x}^{\mathrm{str}}
&=-\hbar\left.
\frac{d\,\omega_{\mathbf qm}(\mathbf R(\Ef_x),0)}
{d\Ef_x}\right|_{\Ef_x=0},
\label{eq:structural_dipole}\\
p_{\mathbf qm,x}^{\mathrm{dir}}
&=-\hbar\left.
\frac{\partial\,\omega_{\mathbf qm}(\mathbf R(0),\Ef_x)}
{\partial\Ef_x}\right|_{\Ef_x=0}.
\label{eq:direct_dipole}
\end{align}
The structural contribution arises from the field-induced atomic displacements, and
the direct contribution from the explicit field dependence of the force constants at
fixed nuclei. We obtain the structural derivatives from quadratic fits over
$|\Ef_x|\le5$~mV/\AA, with convergence and branch-tracking tests in SM
Sec.~\ref{sm:modal}. The structural part dominates, so we analyze it first and add
the direct term at the end of Sec.~\ref{sec:results:mechanism}.

\subsection{The ferron borrows its dipole from the Nb-O bond}
\label{sec:results:mechanism}

\begin{figure*}[t]
\centering
\includegraphics[width=\textwidth]{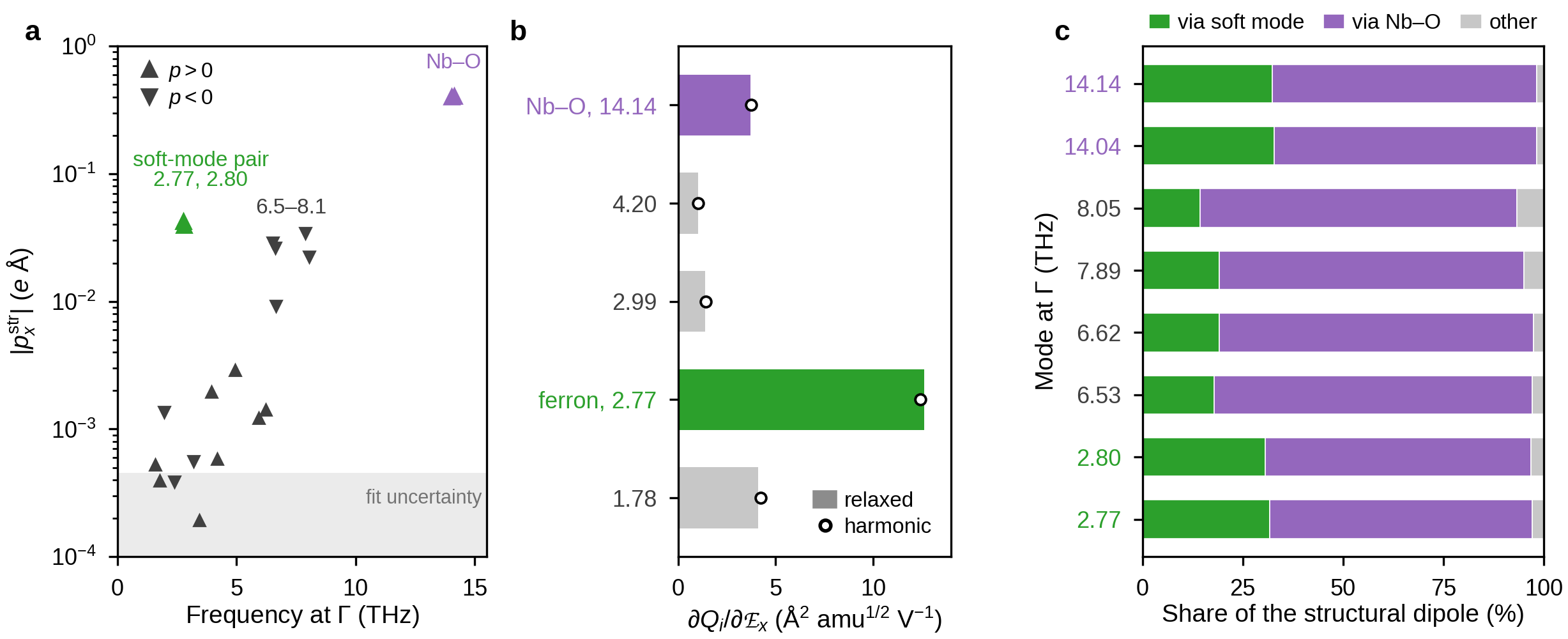}\par
\includegraphics[width=0.5\textwidth]{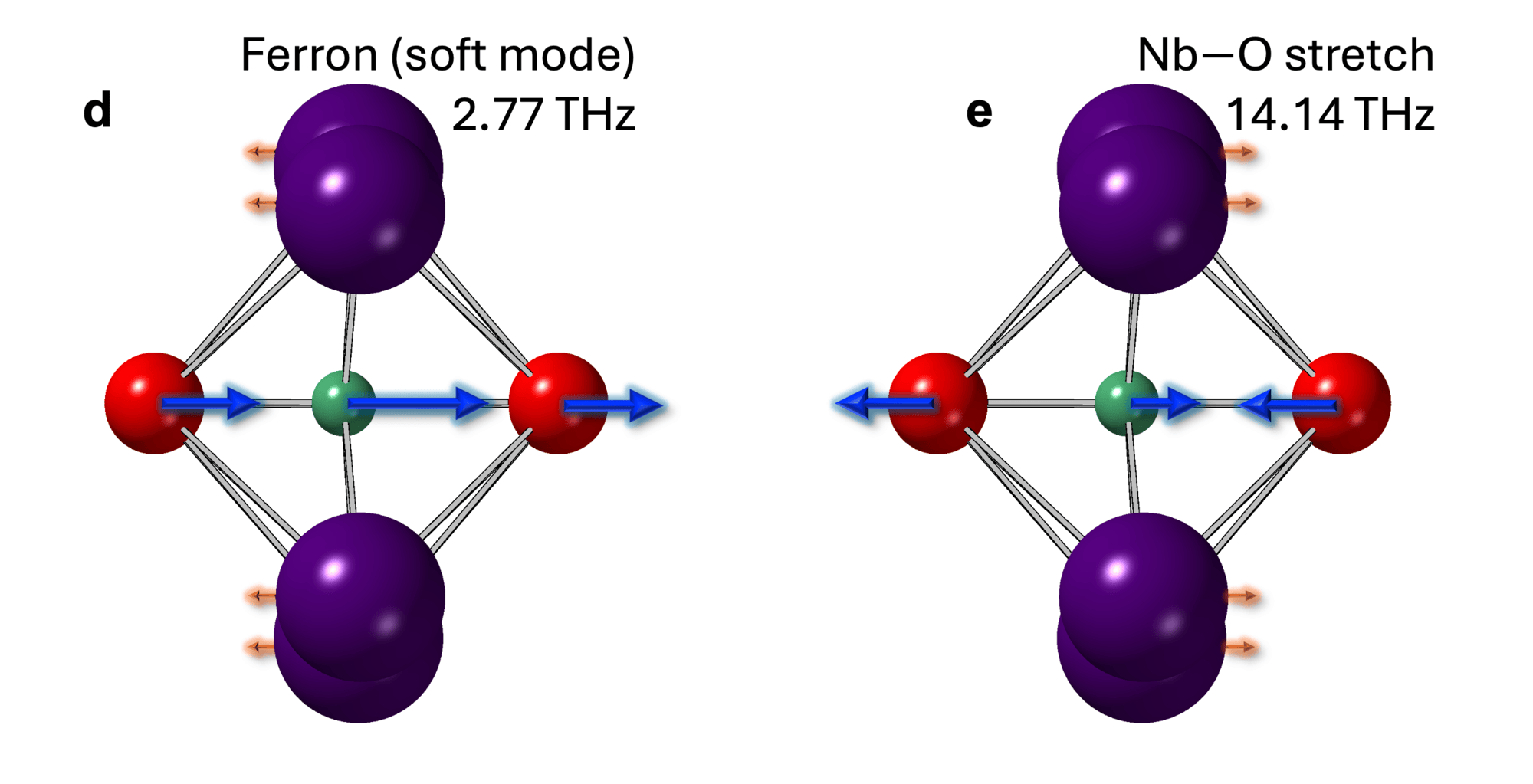}
\caption{
\textbf{{The ferron borrows its dipole from the Nb-O stretching
coordinate.}}
\textbf{a}, Structural dipoles of the optical modes at analytic $\Gamma$; up and down
triangles mark positive and negative values, and the shading the median fit error.
\textbf{b}, Static field response of five polar coordinates from the relaxed
structures (bars) and the harmonic prediction $\mathcal Z_{i,x}/\omega_i^2$
(circles), with phases chosen so that $\mathcal Z_{i,x}>0$.
\textbf{c}, Share of the structural dipole of eight modes supplied by the soft-mode,
Nb-O and other polar coordinates (the 1.78, 2.99 and 4.20~THz A modes).
\textbf{d,e}, Eigenvectors of the soft mode, a nearly rigid Nb-O motion against the
iodine framework, and of the Nb-O stretching mode, which modulates the bond lengths.
All panels refer to the $P_x<0$ domain.
}
\label{fig:mechanism}
\end{figure*}

The field response varies strongly across the phonon spectrum (SM
Fig.~\ref{fig:bands_fields}). The ferron carries a structural dipole about ten times
smaller than those of the Nb-O stretching modes (Table~\ref{tab:dipoles}), and the
other optical modes carry smaller dipoles still, with negative values for several
modes between 6.5 and 8.1~THz (Fig.~\ref{fig:mechanism}a).

\begin{table}[t]
\caption{Excitation dipoles ($e$\AA) of selected modes at analytic $\Gamma$, split
into structural and direct contributions, for the domain with $P_x<0$ at fixed
strain. Fit standard errors of $p^{\mathrm{str}}$ are given in SM
Table~\ref{tab:routes}.}
\label{tab:dipoles}
\centering
\begin{ruledtabular}
\begin{tabular}{lcccc}
Mode & $f$ (THz) & $p^{\mathrm{str}}$ & $p^{\mathrm{dir}}$ & $p^{\mathrm{tot}}$ \\
\hline
Ferron (A)          & 2.769  & 0.0424 & 0.007 & 0.049 \\
Partner (B)         & 2.798  & 0.0396 & 0.007 & 0.047 \\
Nb-O stretching (B) & 14.038 & 0.4051 & 0.056 & 0.461 \\
Nb-O stretching (A) & 14.140 & 0.4080 & 0.056 & 0.464 \\
\end{tabular}
\end{ruledtabular}
\end{table}

This hierarchy does not follow the infrared activity along the polar axis. The
antipolar partners of the ferron and of the Nb-O stretching mode have no mode
effective charge along $x$, yet carry structural dipoles within 7\% of their polar
counterparts (Table~\ref{tab:dipoles}). Mode effective charges describe the
polarization induced linearly by a normal displacement~\cite{GonzeLee1997}, whereas
excitation dipoles measure the field dependence of phonon energies. In a harmonic
lattice with polarization linear in the normal coordinates, a field shifts the
equilibrium positions without changing the frequencies, so a finite excitation dipole
requires lattice anharmonicity or a nonlinear dependence of the polarization on the
displacements~\cite{Tang2022,Pols2026}.

To identify which coordinates supply the dipole, we decompose the structural
contribution at $\Gamma$ into normal coordinates,
\begin{equation}
p_{m,x}^{\mathrm{str}}
=-\hbar\sum_i
\left.\frac{\partial\omega_m}{\partial Q_i}\right|_0
\left.\frac{\partial Q_i}{\partial\Ef_x}\right|_0,
\label{eq:chain}
\end{equation}
where $Q_i$ is a mass-weighted normal coordinate of the zero-field structure, with
harmonic potential $\frac12\omega_i^2Q_i^2$. Each term is the product of the
field-induced displacement of a coordinate and the sensitivity of the frequency to
that displacement.

The field displaces the soft-mode coordinate most, 3.4 times more than the Nb-O
stretching coordinate (Fig.~\ref{fig:mechanism}b), but the ferron frequency is about
seven times more sensitive to the stretching coordinate than to its own. The Nb-O
channel therefore supplies about two thirds of the structural ferron dipole, and the
soft-mode coordinate about one third (Fig.~\ref{fig:mechanism}c--e). The frozen-mode
decomposition reproduces the structural dipoles of the field series within 1\% for
the stretching modes and within 10\% for the eight modes of Fig.~\ref{fig:mechanism}c
(SM Sec.~\ref{sm:anharmonic}). The same channel dominates the other dipole-carrying
phonons: it supplies 65--66\% of the structural dipole of the four positive-dipole
modes and 76--79\% for four of the five negative-dipole modes, so the mechanism is not
restricted to the ferron.

The explicit field dependence of the force constants adds 0.007~$e$\AA\ to the ferron
and its partner and 0.056~$e$\AA\ to each stretching mode. Two independent routes,
the derivative of the mode effective charge and finite-field force
constants~\cite{Souza2002}, agree within about 2\% (SM Sec.~\ref{sm:direct}). This
term, 14\% of the total ferron dipole, leaves the hierarchy unchanged. The Nb-O
channel thus supplies nearly 60\% of the total ferron dipole, the largest single
contribution: the ferron borrows its dipole from the Nb-O bond.


\subsection{Experimental signatures of the ferron dipole}
\label{sec:results:switching}\label{sec:results:thz}
A ferron dipole of 0.05~$e$\AA\ shifts the ferron by 12~GHz per 100~kV\,cm$^{-1}$ at
fixed strain, less than half of the emission linewidth of about
28~GHz~\cite{Zhang2026}. Polarization switching cannot reveal this shift: inversion
relates the two domains, $f_{+P}(\Ef_x)=f_{-P}(-\Ef_x)$, so two remanent states have
identical spectra whatever the size of the dipole, as observed after switching with
fields of about 100~kV\,cm$^{-1}$~\cite{Zhang2026}. The dipole appears only when a
field acts on a prepoled domain during the acquisition, so we consider field-modulated
probes whose domain stability polarization-resolved second-harmonic generation can
verify~\cite{Abdelwahab2022}. The coercive field is about 1~kV\,cm$^{-1}$ under
illumination and an order of magnitude larger in the dark~\cite{Hao2025}, so the
accessible field range depends on the probe.

We build the dielectric function along the polar axis from the analytic-$\Gamma$
frequencies, mode effective charges and electronic permittivity of each field-relaxed
structure,
\begin{equation}
 \varepsilon_{xx}(f,\Ef_x)
 =\varepsilon_{xx}^{\infty}(\Ef_x)
 +\sum_m\frac{A_m(\Ef_x)}
 {f_m^2(\Ef_x)-f^2-i\gamma f},
 \label{eq:thz_dielectric}
\end{equation}
where $A_m=S_{m,x}f_m^2$ is the oscillator weight,
$S_{m,x}=\mathcal Z_{m,x}^2/(\varepsilon_0V\omega_m^2)$ the dimensionless oscillator
strength and $\gamma=0.10$~THz a common, field-independent damping (SM
Sec.~\ref{sm:optics}). The observable is the zero-field electroreflectance
$G_x(f)=\left.\partial R_x/\partial\Ef_x\right|_0$. Because these quantities come from
zero-field calculations on the field-relaxed structures, Eq.~\eqref{eq:thz_dielectric}
contains the structural response only: the direct term would raise the ferron and Nb-O
frequency shifts by about 17 and 14\%, and the explicit field dependence of the mode
charges and of $\varepsilon^\infty_{xx}$ is not included.

The mechanism predicts the largest signal at the frequency of the coordinate that
lends the dipole. In the Nb-O reststrahlen band of a thick crystal, $G_x$ reaches
$+7.8$ percentage points of reflectance per 100~kV\,cm$^{-1}$ near the TO edge at
14.1~THz and $-16$ points near the longitudinal zero at 21.6~THz. For flakes of 100 to
400~nm on high-resistivity Si, which avoids the SiO$_2$ phonon near 460~cm$^{-1}$,
$\delta R_x/R_x$ reaches $(0.6$--$1.9)\times10^{-2}$ per 10~kV\,cm$^{-1}$ (SM
Fig.~\ref{fig:prediction}c) and stays an order of magnitude above the ferron signal
for $\gamma=0.50$~THz. At a wavelength of 21~$\mu$m, far-field infrared microscopy
resolves this band on flakes a few tens of micrometers wide, and near-field
nanospectroscopy reaches it on smaller ones~\cite{Khatib2018}, which makes it the most
direct test of the calculations. Its magnitude measures the dipole of the lending
coordinate, a necessary condition of the mechanism; the coupling itself requires a
perturbation of the Nb-O bond, such as strain, a common control parameter in layered
oxides~\cite{Leon2025CRO}, that changes all dipoles carried by
this channel in proportion. Our strain calculations are consistent with this picture:
uniaxial tension along $x$ shifts the Nb-O modes 8.1--8.2 times faster than the
ferron, close to the ratio of 9.6 between their structural dipoles (SM
Sec.~\ref{sm:mechanical}). Raman spectroscopy already resolves the strain shift of
the longitudinal Nb-O mode~\cite{Cui2025}, so such a test is within reach.

\begin{figure*}[t]
\centering
\includegraphics[width=\textwidth]{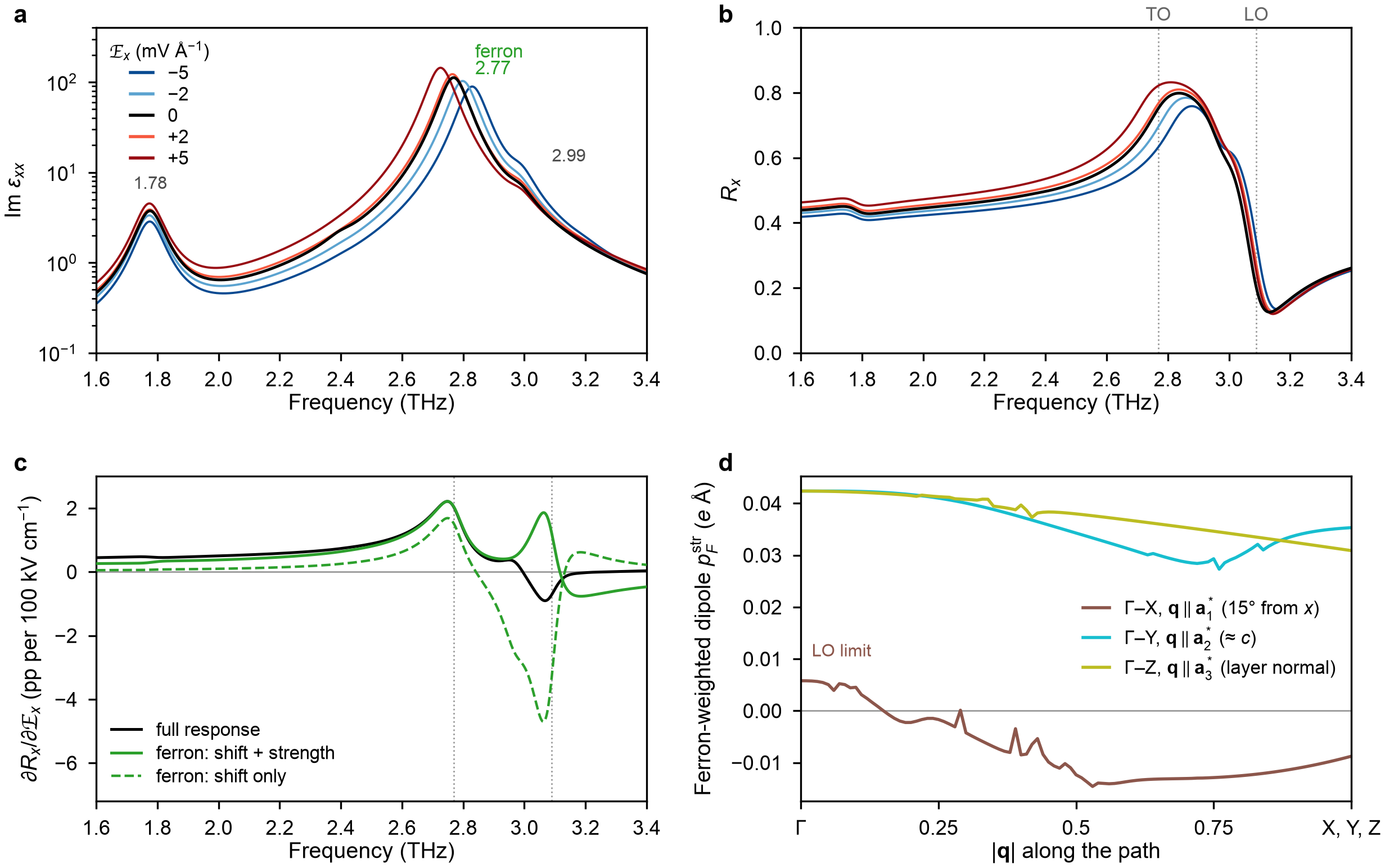}
\caption{
\textbf{{Terahertz electroreflectance and directional dipole of
the ferron.}}
\textbf{a}, $\mathrm{Im}\,\varepsilon_{xx}$ for $\Ef_x=0$, $\pm2$ and $\pm5$~mV/\AA.
\textbf{b}, Normal-incidence reflectance of a thick crystal for the same fields, with
light polarized along $x$. Dotted lines in \textbf{b} and \textbf{c} mark the TO
frequency and the longitudinal zero of the ferron band.
\textbf{c}, Zero-field electroreflectance in percentage points (pp) per
100~kV\,cm$^{-1}$: full response (black), ferron frequency and weight only (solid
green) and ferron frequency only (dashed green). Panels \textbf{a}--\textbf{c} use
$\gamma=0.10$~THz.
\textbf{d}, Structural dipole weighted by the overlap with the ferron eigenvector at
$\Gamma$ (SM Eq.~\eqref{eq:ferron_projected_dipole}) along $\mathbf a_1^*$
($15^\circ$ from the polar axis), $\mathbf a_2^*$ and $\mathbf a_3^*$, with distances
normalized per path; kinks arise where the overlap weights change at branch
crossings.
All panels show the structural response for the $P_x<0$ domain.
}
\label{fig:thz}
\end{figure*}

At the ferron edge, a field opposing the polarization softens the ferron and
increases its oscillator weight (Fig.~\ref{fig:thz}a). Between $-5$ and
$+5$~mV/\AA\ the structural TO frequency moves by 0.10~THz, whereas the longitudinal
zero moves by less than 0.03~THz, so the field reshapes the band on its low-frequency
side (Fig.~\ref{fig:thz}b) and $G_x$ peaks at 2.2 points per 100~kV\,cm$^{-1}$ near
2.75~THz (Fig.~\ref{fig:thz}c). Near the longitudinal zero, the frequency shift alone
gives $-4.7$ points, whereas the full response, which includes the growth of the
oscillator weight, gives $-0.9$ points. This reduction is the signature of a
field-dependent optical coupling. Because it results from a partial cancellation, it
is also the value most sensitive to the omitted direct terms: the direct frequency
shift alone would move it to about $-1.6$ points, and the fixed-nuclei field
derivatives of the mode charges and of $\varepsilon^\infty_{xx}$ remain unknown. For flakes of 100 to
400~nm on SiO$_2$/Si, $\delta R_x/R_x$ reaches $(2.9$--$5.2)\times10^{-3}$ per
10~kV\,cm$^{-1}$. At 3~THz, however, the wavelength of 100~$\mu$m exceeds the lateral
size of exfoliated flakes, so this window requires near-field detection or
millimeter-size crystals.

Coherent emission offers a time-domain route. For an emission
$E_\pm(t)=A\,e^{-t/\tau}\cos[2\pi(f\pm\delta f)t]$ recorded at fields $\pm\Ef_x$, the
difference $E_+-E_-\approx-4\pi\,\delta f\,t\,A\,e^{-t/\tau}\sin(2\pi ft)$ lies in
quadrature with the emission and peaks at $t=\tau$, whereas a change of amplitude
appears in phase. With $\tau=7.5$--11.2~ps, the quadrature signal reaches
0.4--0.6\% of the emission amplitude at 1~kV\,cm$^{-1}$ and 4--6\% at
10~kV\,cm$^{-1}$, the latter only if the pump leaves the domain stable (SM
Fig.~\ref{fig:prediction}d and Sec.~\ref{sm:mechanical}).

These values refer to a lattice at fixed strain. In a free flake, the converse
piezoelectric strain adds a shift with the same parity in field and domain, which we
compute from two cells with $\varepsilon_{xx}=\pm0.5\%$ and relaxed ions (SM
Sec.~\ref{sm:mechanical}). Tension along the polar axis raises $|P_x|$ by 29\% per
percent of strain and hardens the ferron and the Nb-O modes, with
$\partial f/\partial\varepsilon_{xx}=+27$ and $+218$ to $+223$~THz per unit strain. A
field opposing the polarization contracts the polar axis ($d_{11}<0$ for $P_x<0$), so
the strain term has the sign of the fixed-strain shift. With
$|d_{11}|=22$~pm\,V$^{-1}$ measured and 42~pm\,V$^{-1}$ computed~\cite{Wu2022}, it
adds 50--96\% to the ferron shift and 44--83\% to that of the Nb-O modes, so the
stress-free shifts reach 18--23 and 160--206~GHz per 100~kV\,cm$^{-1}$, and the optical
signals above grow accordingly. The two limits
are experimentally separable: the strain follows the field only below the lowest
extensional resonance of the flake, near 100~MHz for a length of 20~$\mu$m along the
polar axis, so a field modulated well above the acoustic resonances isolates the
fixed-strain dipole calculated here, while a quasistatic field measures the
stress-free one. In both limits, all signals reverse with the domain.

\section{Discussion}
\label{sec:discussion}
The calculations separate the coordinate that responds most strongly to a field from
the coordinate that controls the energy of the excitation. In NbOI$_2$ the field
displaces the soft coordinate most, but the ferron energy responds mainly to the Nb-O
stretching coordinate, which tracks the polar distortion and couples anharmonically
to the soft pair. Because the polar instability originates in the Nb-O bonding
channel~\cite{Dansou2026}, the dipole of the soft-mode excitation is set mainly by
this coupling rather than by its own infrared activity, and the same should hold in
other displacive ferroelectrics in which the soft mode couples to a stiff polar bond.
This qualifies the single-order-parameter picture of ferron
dynamics~\cite{Tang2022,Yang2026DW,YeYu2026}, which inherits the soft-mode reduction
of first-principles effective Hamiltonians~\cite{Zhong1995} and treats excitations
transverse to the polarization either as pseudo-Goldstone ferrons~\cite{Manna2026} or
as optical phonons without a dipole~\cite{Tang2022,Yang2026DW}. The partners of the
ferron and of the Nb-O stretching mode fit neither case: they have no infrared activity
along $x$, yet carry dipoles within 7\% of their polar counterparts. A finite dipole therefore does not single out
the excitation of the order parameter, and a minimal model requires at least the soft
coordinate and the stiff bond. Perturbations of the short Nb-O bond, such as strain,
substitution within the NbOX$_2$ family~\cite{Jia2019}, Nb$_{1-x}$Ta$_x$OI$_2$ alloys, in
which Ta stabilizes the polar mode~\cite{Dansou2026}, or interface engineering,
should tune the ferron dipole more efficiently than perturbations of the soft
coordinate alone.

Recent studies place these results in context. Dansou et al. identify the polar and
antipolar instabilities of NbOI$_2$ as distinct order parameters of an undimerized
parent phase, coupled by a dominant repulsive biquadratic term
$\lambda_{P\eta}P^2\eta^2$~\cite{Dansou2026}. In the polar phase this term becomes a
cubic coupling $2\lambda_{P\eta}P_0\,\delta P\,\eta^2$, which provides the soft-mode
channel of the partner dipole; as for the ferron, the Nb-O channel supplies the
remaining two thirds (Fig.~\ref{fig:mechanism}c). Subedi et al. describe the terahertz
upconversion of the ferron to a 7.0~THz optical phonon through the couplings
$Q_FQ_7^2$ and $Q_F^2Q_7^2$, in which the ferron coordinate modulates the frequency of
the other mode~\cite{Subedi2026}. The borrowed dipole rests on the analogous term
$Q_{\mathrm{NbO}}Q_F^2$, in which the Nb-O coordinate modulates the ferron frequency,
so intermode anharmonicity governs both the nonlinear dynamics and the linear field
response of the ferron. Yaniv and Juraschek estimate the dipole of a ferron from the
cubic self-anharmonicity of a single polar mode and find about 0.14~$e$\AA\ in
SnTe~\cite{Yaniv2026}. This estimate corresponds to the term $i=m$ of
Eq.~\eqref{eq:chain}, which in NbOI$_2$ carries only about one third of the structural
dipole of the ferron. In NbOI$_2$ the two channels add, but their relative sign is not
fixed by symmetry, so a single-mode estimate does not bound the dipole from either side.
Whether stiff polar coordinates also dominate the ferron dipole in other
ferroelectrics, such as SnTe, remains to be tested.

The unchanged frequency after switching follows from inversion symmetry and places no
bound on the dipole. A field applied to a prepoled domain instead shifts the ferron by
12~GHz per 100~kV\,cm$^{-1}$ at fixed strain and by 18--23~GHz in a free flake, where
the converse piezoelectric strain adds a shift of the same sign. Three measurements, all
linear in a subcoercive field, test this picture. Far-infrared electroreflectance of the
Nb-O band, the most accessible, probes the lending coordinate itself and changes the
reflectance of thin flakes by up to 2\% per 10~kV\,cm$^{-1}$. Terahertz
electroreflectance at the ferron edge, a few parts per thousand per
10~kV\,cm$^{-1}$, separates optical weight from frequency shift. The field-modulated
coherent emission measures the frequency shift directly through its phase: the
quadrature signal reaches 0.4--0.6\% of the emission amplitude at 1~kV\,cm$^{-1}$,
below the coercive field under illumination, and 4--6\% at 10~kV\,cm$^{-1}$ if the
pump leaves the domain stable. These optical estimates contain the structural response
only. Opposite domains provide an internal check of sign and magnitude, and Raman
measurements of the strain shifts of the ferron and of the Nb-O modes, whose calculated
ratio of about eight is close to that of their dipoles, would test the borrowing
mechanism independently. In devices, the electroreflectance, with a sign set by the
domain, amounts to a non-destructive optical readout of the ferroelectric state.

Beyond $\Gamma$, the dipole depends on the direction of propagation. Weighted by the
overlap of each branch with the ferron eigenvector at $\Gamma$ (SM
Sec.~\ref{sm:optics}), the structural dipole stays between 0.028 and 0.042~$e$\AA\
for wave vectors perpendicular to the polar axis, but changes sign along the
near-polar $\Gamma$-X direction, where the soft-mode character spreads into branches
with negative dipoles (Fig.~\ref{fig:thz}d). For a single branch,
$\partial v_{g,x}/\partial\Ef_x=-\hbar^{-1}\partial p_{\mathbf qm,x}/\partial q_x$, so
a wave-vector-dependent dipole makes the propagation of coherent ferrons field
dependent. A minimal long-wavelength model, which reproduces the order of magnitude
of the measured wavepacket velocities and their increase with thickness, gives a
change of the front velocity of 4--5\% per 100~kV\,cm$^{-1}$ (SM
Sec.~\ref{sm:packet}). This estimate assumes that the first standing-wave slab
branch carries the signal and depends on which branches the pump excites. Within a constant relaxation time, the same dipoles assign
most of the heat-driven polarization current to the Nb-O branches (SM
Sec.~\ref{sm:transport}), a result that mode-resolved lifetimes must confirm.

Several approximations define the scope of these numbers. The calculations use
harmonic PBE+D3 phonons in a cell with the experimental in-plane periods, which place
the ferron 11.5\% below the coherent emission frequency~\cite{Choe2026}.
Variable-cell relaxation shortens the polar period by 0.6\% and reduces the Nb-O bond
asymmetry by 28\% (SM Sec.~\ref{sm:parameters}). Along the polar path at fixed
lattice vectors, a smaller distortion increases the structural ferron dipole and
leaves the Nb-O dipole nearly unchanged, so the dipoles of the experimental cell are,
if anything, conservative for the ferron. The strain term of
Sec.~\ref{sec:results:thz} raises the shifts of a free flake by a factor of 1.4--2.0;
it keeps only $\varepsilon_{xx}$ and takes $d_{11}$ from Ref.~\cite{Wu2022}. The
zone-resolved and optical results contain the structural part only, and the damping
is phenomenological.

\section{Conclusions}

We computed the excitation dipole of every phonon of bulk NbOI$_2$ under finite
electric fields. The ferron carries one tenth of the dipole of the Nb-O stretching
modes and borrows about two thirds of its structural part from anharmonic coupling to
the Nb-O stretching coordinate rather than from its own soft-mode anharmonicity. Its
antipolar partner, inactive in the infrared along the polar axis, carries a nearly
equal dipole, so excitation dipoles and mode effective charges measure different
properties, and the field response of a soft excitation can be set by a stiff
coordinate to which it couples.

We hypothesize that the dipole has escaped detection because switching experiments
compare two remanent domains, which inversion symmetry makes spectrally identical
whatever the dipole, and because fields that leave the domain intact shift the ferron
by much less than its emission linewidth. If so, the dipole should become visible when
a subcoercive field acts on a prepoled domain during the measurement, through changes
of the far-infrared reflectance of the Nb-O band, the terahertz reflectance at the
ferron edge and the phase of the coherent emission that are linear in the field and
reverse with the domain. Its origin can be probed through perturbations of the Nb-O
bond: uniaxial strain shifts the Nb-O modes about eight times more than the ferron,
close to the ratio of their dipoles, so Raman measurements of both strain shifts, or
substitution within the NbOX$_2$ family, would test the borrowing mechanism.

Beyond NbOI$_2$, these results suggest that the dipole of a collective polarization
excitation need not be set mainly by the self-anharmonicity of the mode associated
with the ferroelectric order parameter. Anharmonic coupling to other lattice
coordinates offers an additional route to control excitation dipoles, and strain,
chemical substitution and interface engineering could tailor these couplings and,
with them, the field response of ferrons in other ferroelectrics.

\section{Methods}
\label{sec:methods}

\paragraph*{Electronic structure and finite fields.}
We describe bulk NbOI$_2$ with Quantum ESPRESSO~\cite{Giannozzi2009,Giannozzi2017},
the PBE functional~\cite{Perdew1996}, PSLibrary PAW datasets~\cite{DalCorso2014} and
D3(BJ) dispersion~\cite{Grimme2010,Grimme2011}, with cutoffs of 70 and 700~Ry, a
$\Gamma$-centered $8\times4\times8$ $k$ mesh and an SCF threshold of $10^{-11}$~Ry,
in the eight-atom primitive cell with the experimental in-plane periods (SM
Sec.~\ref{sm:parameters}). A homogeneous field $\Ef_x$ enters through the Berry-phase
electric enthalpy $\mathcal F=U-V\Ef_xP_x$~\cite{Nunes2001,Souza2002,Umari2002},
which we minimize with respect to all internal coordinates for
$\Ef_x=0,\pm1,\pm2,\pm5,\pm10$~mV/\AA, with the field-polarized electronic state
updated self-consistently and the field included in the ionic forces. Each field
starts from the previous one, so all structures belong to the domain with $P_x<0$ (SM
Sec.~\ref{sm:fields}).

\paragraph*{Phonons and branch assignment.}
For each field we compute force constants with
Phonopy~\cite{Togo2023JPSJ,Togo2023JPCM} in a 128-atom supercell that preserves the
twofold axis (SM Sec.~\ref{sm:phonons}), with a $2\times2\times2$ $k$ mesh and the
zero-field Hamiltonian at the field-relaxed coordinates $\mathbf R(\Ef_x)$. Because
$\mathbf R(\Ef_x)$ is not an equilibrium of this Hamiltonian, we subtract the forces of
the undisplaced supercell and use paired displacements, which cancel the residual
forces to first order. Born charges and $\varepsilon^\infty$ from
DFPT~\cite{Baroni2001} at each $\mathbf R(\Ef_x)$, computed without D3, which does not
contribute to them at fixed nuclei, enter the non-analytic
correction~\cite{GonzeLee1997}. At every wave vector we compute the overlaps
\begin{equation}
O_{mn}(\mathbf q,\Ef_x)=
\bigl|\mathbf e_{\mathbf qm}^\dagger(0)\,\mathbf e_{\mathbf qn}(\Ef_x)\bigr|^2
\label{eq:overlap}
\end{equation}
and solve the linear assignment problem that maximizes the total
overlap~\cite{Virtanen2020}, so branches keep their identity through field-induced
crossings.

\paragraph*{Dipoles.}
We obtain $p^{\mathrm{str}}$ from Eq.~\eqref{eq:structural_dipole} with a quadratic
fit over the seven fields with $|\Ef_x|\le5$~mV/\AA; central differences and the
fields at $\pm10$~mV/\AA\ serve as checks (SM Sec.~\ref{sm:modal}). The direct term,
$p_m^{\mathrm{dir}}=(\hbar/2\omega_m)\,\partial\mathcal Z_{m,x}/\partial Q_m$, is
computed at $\Gamma$ from DFPT Born charges at $\pm Q_m$ and, independently, from
$\Gamma$ phonons of the structures relaxed at $\pm2$~mV/\AA\ with the field off and on
(SM Sec.~\ref{sm:direct}).

\paragraph*{Strain response.}
We apply $\varepsilon_{xx}=\pm0.5\%$ by scaling the $x$ components of the three lattice
vectors, relax the ions with PBE+D3 at fixed cell and compute, in each cell, the
$\Gamma$ phonons of the eight-atom cell with paired displacements, the Berry-phase
polarization and the stress. Central differences give $\partial f_m/\partial\varepsilon_{xx}$,
the proper piezoelectric coefficient $e_{11}$ and the elastic constants $C_{i1}$ with
relaxed ions (SM Sec.~\ref{sm:mechanical}).

\paragraph*{Coupling decomposition.}
For a stable nondegenerate mode, a cubic expansion of the energy and a quadratic
expansion of the dipole in normal coordinates give
\begin{equation}
p_{m,x}=\frac{\hbar}{2\omega_m}
\left[\frac{\partial\mathcal Z_{m,x}}{\partial Q_m}-\sum_i\Phi_{mmi}
\frac{\mathcal Z_{i,x}}{\omega_i^2}\right],\,\,
\Phi_{mmi}=\frac{\partial\omega_m^2}{\partial Q_i}.
\label{eq:pdecomp}
\end{equation}
The first term is the direct contribution. In the second, the field displaces each
polar coordinate by $\mathcal Z_{i,x}\Ef_x/\omega_i^2$, and $\Phi_{mmi}$ transfers this
displacement to the frequency of mode $m$. We compute $\Phi_{mmi}$ for the five polar
modes with the largest $|\mathcal Z_{i,x}|/\omega_i^2$ from frozen distortions
$\pm Q_i$ (SM Sec.~\ref{sm:anharmonic}). The path of Eq.~\eqref{eq:polar_path} uses
the Berry-phase polarization~\cite{KingSmith1993,Resta1994} and a $C2/m$ reference
obtained by centering the Nb atoms and symmetrizing (SM Sec.~\ref{sm:path}).

\paragraph*{Optics, propagation and transport.}
The reflectance follows from Eq.~\eqref{eq:thz_dielectric} with the Fresnel formula
at normal incidence, and the electroreflectance from the fitted field dependence of
$f_m$, $A_m$ and $\varepsilon^\infty_{xx}$ (SM Sec.~\ref{sm:optics}). The
long-wavelength model, the wavepacket synthesis, the velocity estimators and the slab
comparison are described in SM Sec.~\ref{sm:packet}. Transport coefficients use group
velocities on a shifted $12\times6\times6$ mesh of each field-relaxed structure, with
branches assigned at zero field and a constant relaxation time (SM
Sec.~\ref{sm:transport}).

\section*{Declaration of AI Use}
Claude (Anthropic) and ChatGPT (OpenAI) were used to assist in cross-checking the statistical analyses and verifying the consistency of the results. The authors retain full responsibility for the analyses, interpretation, and scientific conclusions presented in this manuscript.

\section*{Acknowledgments}
AL Thanks financial support from ANID-FONDECYT Initiation grant N. 11251906.
Powered@NLHPC: This research was partially supported by the supercomputing infrastructure of the NLHPC (CCSS210001).

\bibliographystyle{apsrev4-2}
\bibliography{suya}

\newpage
\clearpage
\onecolumngrid
\raggedbottom
\setcounter{section}{0}
\setcounter{equation}{0}\setcounter{table}{0}\setcounter{figure}{0}
\renewcommand{\thesection}{S-\Roman{section}}
\renewcommand{\thesubsection}{\thesection.\Alph{subsection}}
\renewcommand{\theequation}{S\arabic{equation}}
\renewcommand{\thetable}{S\arabic{table}}
\renewcommand{\thefigure}{S\arabic{figure}}
\renewcommand{\theHsection}{supp.\arabic{section}}
\renewcommand{\theHsubsection}{supp.\arabic{section}.\arabic{subsection}}
\renewcommand{\theHequation}{supp.\arabic{equation}}
\renewcommand{\theHtable}{supp.\arabic{table}}
\renewcommand{\theHfigure}{supp.\arabic{figure}}

\setcounter{page}{1}
\renewcommand{\thepage}{S\arabic{page}}

\begin{center}
{\large\bfseries Supplemental Material}\\[4pt]
Electric-field control of terahertz ferrons in NbOI$_2$ through a borrowed dipole
\end{center}

\section{Structure and computational details}
\label{sm:parameters}\label{sm:phonons}

We use Quantum ESPRESSO 7.4.1~\cite{Giannozzi2009,Giannozzi2017}, Phonopy
4.5.0~\cite{Togo2023JPSJ,Togo2023JPCM}, the PBE functional~\cite{Perdew1996} and the
PAW datasets \nolinkurl{Nb.pbe-spn-kjpaw_psl.1.0.0},
\nolinkurl{I.pbe-n-kjpaw_psl.1.0.0} and
\nolinkurl{O.pbe-n-kjpaw_psl.1.0.0}~\cite{DalCorso2014}, with cutoffs of 70 and
700~Ry, fixed occupations and no spin polarization or spin-orbit coupling. Energies,
forces and relaxations include D3 with Becke-Johnson damping
(\texttt{dftd3\_version}=4)~\cite{Grimme2010,Grimme2011}. At fixed nuclei this
correction has no field dependence and adds nothing to the Born charges or
$\varepsilon^\infty$, so DFPT and Berry-phase calculations omit it on the D3-relaxed
geometries. Force and finite-field calculations use \texttt{nosym} and
\texttt{noinv} (Table~\ref{tab:params}).

\begin{table}[htb]
\caption{Electronic settings. All meshes are unshifted and $\Gamma$-centered. The
ionic force and energy thresholds are $4\times10^{-6}$~Ry/bohr and $10^{-8}$~Ry.
DFPT uses \texttt{tr2\_ph} $=10^{-14}$; Berry calculations use eight points
per string. Paired Phonopy displacements have magnitude 0.02~bohr.}
\label{tab:params}
\begin{ruledtabular}
\begin{tabular}{lccc}
Calculation & Atoms & $k$ mesh & SCF threshold (Ry) \\
\hline
Finite-field relaxation & 8 & $8\times4\times8$ & $10^{-11}$ \\
Field-series force constants & 128 & $2\times2\times2$ & $10^{-9}$ \\
DFPT reference SCF & 8 & $8\times4\times8$ & $10^{-9}$ \\
Berry-phase polarization & 8 & $8\times4\times8$ & $10^{-9}$ \\
Path and frozen-mode forces & 8 & $8\times4\times8$ & $10^{-10}$ \\
Field off/on $\Gamma$ control & 8 & $8\times4\times8$ & $10^{-11}$ \\
Strained cells: relaxation and $\Gamma$ forces & 8 & $8\times4\times8$ & $10^{-10}$ \\
\end{tabular}
\end{ruledtabular}
\end{table}

\begin{figure}[tb]
 \centering
 \includegraphics[width=\linewidth]{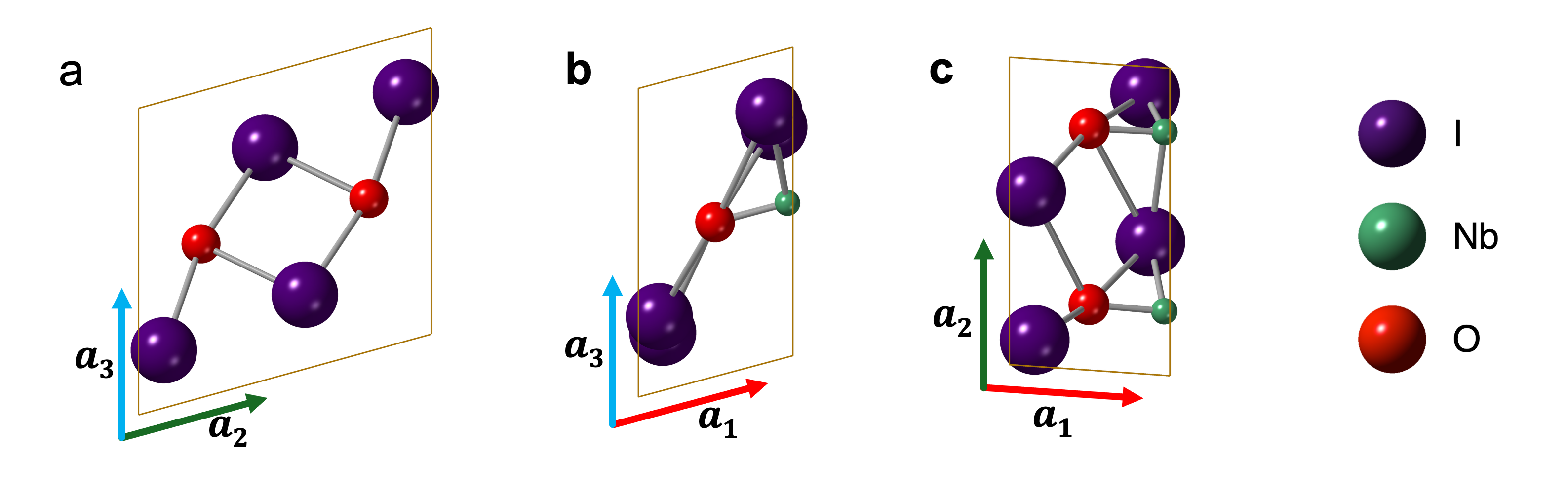}
 \caption{\textbf{Bulk primitive cell and lattice-vector convention.}
 \textbf{a--c}, Three orientations of the eight-atom primitive cell
 of NbOI$_2$. The displayed lattice directions are
 $(\mathbf a_2,\mathbf a_3)$ in \textbf{a},
 $(\mathbf a_1,\mathbf a_3)$ in \textbf{b}, and
 $(\mathbf a_1,\mathbf a_2)$ in \textbf{c}.
 Purple, green and red spheres denote I, Nb and O, respectively.
 Orange outlines delimit the primitive cell. Red, green and blue
 arrows indicate the direct lattice vectors $\mathbf a_1$,
 $\mathbf a_2$ and $\mathbf a_3$, respectively.}
 \label{fig:sm:primitive_cell}
\end{figure}

The in-plane periods follow the PBE+D3 bond geometry of Supplementary Table~2 of
Ref.~\cite{Huang2025}: the short and long Nb-O distances give
$|\mathbf a_1|=1.83383+2.09098=3.92481$~\AA, and the Nb-Nb distances give
$|\mathbf a_2|=3.14309+4.37703=7.52012$~\AA. The third vector follows our PBE+D3
relaxation,
\begin{equation}
 \mathbf a_1=(3.924810,0,0),\quad
 \mathbf a_2=(0,7.520120,0),\quad
 \mathbf a_3=(1.962405,-2.025198,7.332012)~\text{\AA},
 \label{sm:eq:lattice}
\end{equation}
with $V=216.405$~\AA$^3$ and two formula units; the masses are 92.90638, 126.90447
and 15.99940~amu for Nb, I and O. The Cartesian axes satisfy $x\parallel\mathbf a_1$
(polar), $y\parallel\mathbf a_2$ and $z\parallel\mathbf a_1\times\mathbf a_2$
(normal to the layers), as shown in Fig.~\ref{fig:sm:primitive_cell}. We relax the
internal coordinates (Table~\ref{tab:positions}) and keep these lattice vectors
throughout the field series.

\begin{table}[tb]
\caption{Fractional coordinates of the zero-field ferroelectric structure
($P_x<0$), in the basis $(\mathbf a_1,\mathbf a_2,\mathbf a_3)$.}
\label{tab:positions}
\begin{ruledtabular}
\begin{tabular}{lccc}
Atom & $\xi_1$ & $\xi_2$ & $\xi_3$ \\
\hline
Nb & 0.9644313 & 0.7915372 & 0.5012600 \\
Nb & 0.9656930 & 0.2084629 & 0.4987365 \\
I  & 0.8777960 & 0.5680559 & 0.7572542 \\
I  & 0.8453575 & 0.0864585 & 0.8120168 \\
I  & 0.1573761 & 0.9135416 & 0.1879796 \\
I  & 0.1350520 & 0.4319442 & 0.2427423 \\
O  & 0.4955156 & 0.7865597 & 0.5017261 \\
O  & 0.4972434 & 0.2134404 & 0.4982703 \\
\end{tabular}
\end{ruledtabular}
\end{table}

The relaxed Nb-O distances (1.8399 and 2.0857~\AA), Nb-Nb distances (3.1405 and
4.3797~\AA) and nearest interlayer I-I distance (3.9624~\AA) agree within 0.35\% with
the PBE+D3 values of Ref.~\cite{Huang2025}; the bond asymmetry
$\Delta_{\mathrm{NbO}}=d_{\mathrm{long}}-d_{\mathrm{short}}=0.2458$~\AA\ differs by
4.4\% from 0.2572~\AA. The soft mode at 2.769~THz lies 2.1\% below the reported DFT
value and 11.5\% below the coherent emission at 3.13~THz~\cite{Choe2026} (11.7\% below
the Raman frequency of 3.137~THz), and the stretching modes lie
1.3--1.4\% below the reported DFT values (Table~\ref{tab:gamma}). The polar
distortion is sensitive to the cell: variable-cell relaxation shortens $|\mathbf a_1|$
to 3.896~\AA\ and reduces $\Delta_{\mathrm{NbO}}$ from 0.246 to 0.176~\AA, and a VASP
cross-check~\cite{Kresse1996,KresseJoubert1999} gives 3.888~\AA\ and a reduction from
0.258~\AA, its value in the fixed cell, to 0.171~\AA. The fixed periods, 3.925 and
7.520~\AA, agree within 0.1\% with the experimental periods, 3.92~\AA\ along the
polar axis and 7.52~\AA\ perpendicular to it within the layers~\cite{ZhangZ2024}, whereas variable-cell
PBE+D3 underestimates the polar period by 0.6\%. We therefore use this fixed-cell
reference, which the dipoles characterize. Within it, the polar path indicates the
sensitivity to the size of the distortion: from finite differences between
$\lambda=0.9$, 1 and 1.1 with the susceptibility of route B (Sec.~\ref{sm:modal}), the
ferron dipole is 0.053~$e$\AA\ near $\lambda=0.95$ and 0.037~$e$\AA\ near
$\lambda=1.05$, whereas that of the polar Nb-O stretching mode stays between 0.41 and
0.43~$e$\AA. A smaller distortion therefore raises the ferron dipole and leaves the
Nb-O dipole nearly unchanged.

\begin{table}[tb]
\caption{Selected analytic-$\Gamma$ frequencies (THz). Reference DFT
and Raman values are from Supplementary Table~1 of Ref.~\cite{Huang2025}.
The last column gives $100(f-f_{\mathrm{ref}})/f_{\mathrm{ref}}$
relative to the reference DFT value. Blank entries indicate Raman values
not listed in that table.}
\label{tab:gamma}
\begin{ruledtabular}
\begin{tabular}{lrrrr}
Mode & This work & Ref. DFT & Ref. Raman & Difference (\%) \\
\hline
A, low frequency & 1.777 & 1.788 & & $-0.6$ \\
Ferroelectric TO (A) & 2.769 & 2.829 & 3.137 & $-2.1$ \\
A & 2.985 & 2.990 & 2.978 & $-0.2$ \\
A & 6.230 & 6.225 & 6.236 & $+0.1$ \\
Nb-O stretch (B) & 14.038 & 14.218 & & $-1.3$ \\
Nb-O stretch (A) & 14.140 & 14.335 & & $-1.4$ \\
\end{tabular}
\end{ruledtabular}
\end{table}

Since $\mathbf a_3\cdot\mathbf a_1/|\mathbf a_1|^2=1/2$, the eight-atom cell is the
primitive cell of a centered monoclinic lattice with conventional cell
$(\mathbf a_1,\mathbf a_2,\mathbf c)$, $\mathbf c=2\mathbf a_3-\mathbf a_1=(0,-4.050,14.664)$~\AA,
and twofold axis along $\mathbf a_1$. In the primitive basis the rotation $C_{2x}$ and
our supercell matrix ($\mathbf A_j=\sum_iS_{ij}\mathbf a_i$) are
\begin{equation}
\mathsf R=\begin{pmatrix}1&0&1\\0&-1&0\\0&0&-1\end{pmatrix},\qquad
\mathsf S=\begin{pmatrix}4&0&-1\\0&2&0\\0&0&2\end{pmatrix},
\end{equation}
and a supercell keeps the rotation only if $\mathsf S^{-1}\mathsf R\mathsf S$ is an
integer matrix; here it equals $\mathrm{diag}(1,-1,-1)$. The resulting 128-atom cell,
$(4\mathbf a_1,2\mathbf a_2,2\mathbf a_3-\mathbf a_1)$, has nearly equal shortest
vectors (15.04, 15.21 and 15.70~\AA) and four Nb-O-Nb repeats along the polar chain.
With a tolerance of $10^{-4}$, spglib finds 32 operations in it, whereas the diagonal
$4\times2\times2$ supercell, for which $(\mathsf S^{-1}\mathsf R\mathsf S)_{13}=1/2$,
keeps only the 16 translations. The rotation halves the number of displacements from
48 to 24 and separates the $\Gamma$ modes exactly into A modes, polarized along $x$,
and B modes, polarized in the $yz$ plane, which the branch assignment and
Eq.~\eqref{eq:pdecomp} use. Born charges and $\varepsilon^\infty$ from DFPT at each
field-relaxed structure are symmetrized, corrected to $\sum_\kappa Z^*_\kappa=0$ and
enter the Gonze-Lee non-analytic term~\cite{GonzeLee1997} (Phonopy QE units, factor
2). Because $\mathbf b_1$ lies at $\arctan(1.962/7.332)=15.0^\circ$ from $x$, the
path $\Gamma$-X does not follow the polar axis, and the longitudinal frequency for
$\mathbf q\parallel x$, which sets the reflectance edge, is evaluated separately.

\section{Finite fields, branch assignment and dipoles}
\label{sm:fields}\label{sm:modal}

We minimize $\mathcal F=U-V\Ef_xP_x$ with the Berry-phase finite-field implementation
of Quantum ESPRESSO~\cite{Nunes2001,Souza2002,Umari2002} (\texttt{lelfield}, three
Berry-phase iterations per SCF step), which imposes fixed-field boundary conditions.
The fields follow the sequence $0\to\pm1\to\pm2\to\pm5\to\pm10$~mV/\AA; each step
restarts from the wave functions and coordinates of the previous one, linearly
extrapolated for $\pm5$ and $\pm10$~mV/\AA, so all structures remain in the domain
with $P_x<0$. For the opposite domain, $f_m^{(+P)}(\Ef_x)=f_m^{(-P)}(-\Ef_x)$ and all
dipoles change sign. The relaxations use damped dynamics, because along the soft
coordinate the last energy gains fall below the noise of the BFGS line search, and an
SCF threshold of $10^{-11}$~Ry keeps the force noise below the convergence criterion.
The functional is stable while $e|\Ef_x|N_k|\mathbf a_1|$ stays below the gap: with
$N_k=8$, the largest field gives 0.31~eV, compared with a PBE gap of 0.82~eV. Berry
phases along $\mathbf b_1$ give $P_x$ directly~\cite{KingSmith1993,Resta1994}, with
polarization quantum $e|\mathbf a_1|/V=29.06~\mu$C/cm$^2$ and the branch followed by
continuity from the centrosymmetric reference; the phase along $\mathbf b_3$ serves as
a control.

The eigenvectors of $D(\mathbf q)\mathbf e_{\mathbf qm}=\omega_{\mathbf qm}^2\mathbf e_{\mathbf qm}$
satisfy $\mathbf e_{\mathbf qm}^\dagger\mathbf e_{\mathbf qn}=\delta_{mn}$, and all
field comparisons keep the same cell, atom order, Cartesian frame and wave vectors.
With $\bar M_\kappa=M_\kappa/m_u$, the mode charge is
\begin{equation}
\widetilde Z_{\mathbf qm,\alpha}=\sum_{\kappa\beta}
Z^*_{\kappa,\alpha\beta}\frac{e_{\mathbf qm,\kappa\beta}}{\sqrt{\bar M_\kappa}},
\qquad \mathcal Z_{\mathbf qm,\alpha}=\frac{e}{\sqrt{m_u}}
\widetilde Z_{\mathbf qm,\alpha},
\label{sm:eq:charge}
\end{equation}
with $\widetilde Z$ in $e/\sqrt{\mathrm{amu}}$ and $\mathcal Z$ in SI units. At
analytic $\Gamma$, $\mathcal Z$ is the infrared mode charge and
$\sqrt{\hbar/2\omega_m}\,\mathcal Z_{m,x}$ the one-phonon transition dipole; neither
is the excitation dipole of Eq.~\eqref{eq:excitation_dipole}.

Each field is assigned directly to the zero-field reference through
Eq.~\eqref{eq:overlap} with the Hungarian algorithm of SciPy~\cite{Virtanen2020},
which avoids accumulating permutations and exposes ambiguous matches, although it
does not fix the basis at an exact degeneracy. Frequencies depend only on $O_{mn}$,
signed projections use the zero-field eigenvectors, and the packet of
Eq.~\eqref{sm:eq:packet} is quadratic in each eigenvector of Eq.~\eqref{eq:Hq}, so no
sign convention across fields enters the results. We fit $f=a+b\Ef_x+c\Ef_x^2$ over the
seven fields with $|\Ef_x|\le5$~mV/\AA\ and take $p^{\mathrm{str}}=-hb$, with
$h=4.135667696\times10^{-3}$~eV/THz, so that THz and V/\AA\ give $e$\AA. The fit
standard error measures the scatter about the quadratic model, not convergence or
functional uncertainty. Central differences at 1, 2, 5 and 10~mV/\AA\ serve as checks;
they share the force data and are not statistically independent.

\begin{figure*}[t]
\centering
\includegraphics[width=\textwidth]{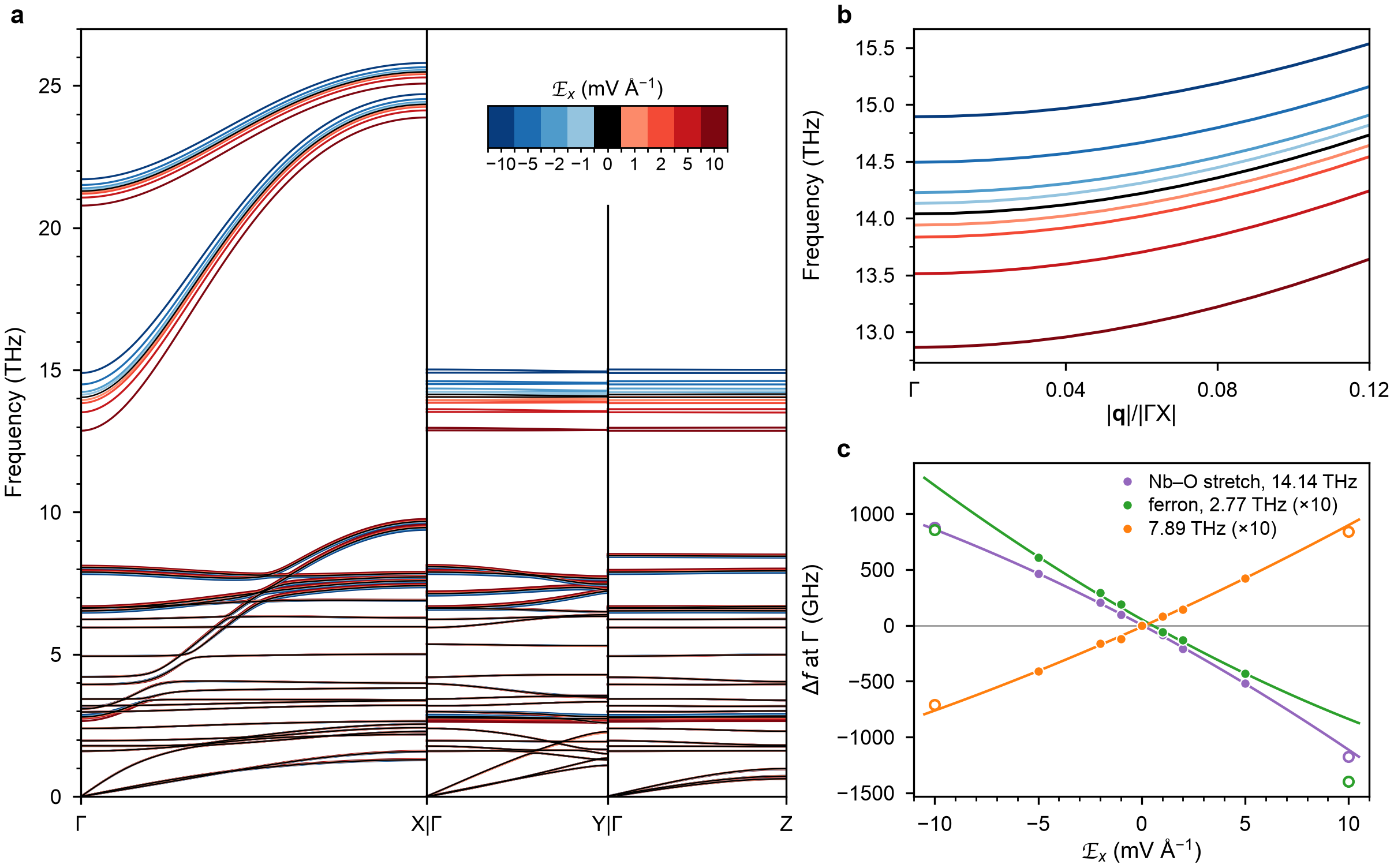}
\caption{\textbf{Electric-field dependence of the phonon spectrum of bulk
NbOI$_2$.}
\textbf{a}, Phonon dispersions along the disconnected paths
$\Gamma$-X, $\Gamma$-Y and $\Gamma$-Z for the nine fields.
Blue and red shades denote negative and positive fields, respectively,
and black denotes zero field. X$=(1/2,0,0)$, Y$=(0,1/2,0)$ and
Z$=(0,0,1/2)$ in reciprocal fractional coordinates. The spectra include
the non-analytic electrostatic correction and its direction-dependent
$\Gamma$ limits.
\textbf{b}, Lower Nb-O stretching branch within the first 12\% of
$\Gamma$-X. The horizontal axis gives the reciprocal distance normalized
by the length of $\Gamma$-X.
\textbf{c}, Frequency shifts at analytic $\Gamma$ for the Nb-O stretching
mode at 14.14~THz, the ferron at 2.77~THz and the mode at 7.89~THz.
The last two shifts are multiplied by 10. Filled symbols mark the seven
fields within $|\Ef_x|\le5$~mV/\AA; lines show quadratic fits
to these fields and their extrapolation. Open symbols mark the fields at
$\pm10$~mV/\AA, outside the fit window. All panels refer to the domain
with $P_x<0$.}
\label{fig:bands_fields}
\end{figure*}

Figure~\ref{fig:bands_fields} shows the dispersions for all fields. The Nb-O
stretching branches shift most, softening under positive fields, and disperse
strongly only along $\Gamma$-X, where the uppermost branch starts at 21.3~THz, the
longitudinal limit of the 14.14~THz A mode for $\mathbf q\parallel\mathbf a_1^*$;
along $\Gamma$-Y and $\Gamma$-Z both stretching modes stay near 14~THz. Several modes
between 6 and 10~THz harden under positive fields, and the 7.89~THz mode carries
$-0.034$~$e$\AA, parallel to the spontaneous polarization. The fields at
$\pm10$~mV/\AA\ test the quadratic extrapolation. The stretching mode departs from it
by about 2\% and 5\% at $-10$ and $+10$~mV/\AA, and the 7.89~THz mode by 7\% and 12\%.
The ferron departs strongly and asymmetrically: it softens by 140~GHz at
$+10$~mV/\AA\ instead of the extrapolated 82~GHz, and hardens by 86~GHz at
$-10$~mV/\AA\ instead of 123~GHz. Including all nine fields changes its slope by about
8\%, so the dipoles characterize the restricted window. On this symmetric grid the
fitted slope does not depend on the even terms, so the change comes from odd terms of
third and higher order; a cubic fit over the nine fields gives 0.0412~$e$\AA\ for the
ferron and 0.4012 and 0.4043~$e$\AA\ for the stretching modes, within 3\% of the
values of Table~\ref{tab:dipoles}. Within $|\Ef_x|\le5$~mV/\AA\ the fitted curvature of
the ferron is small and follows the scatter of the points at $\pm1$ and
$\pm2$~mV/\AA, whose central differences, 0.062 and 0.035~$e$\AA, bracket the fitted
value; the difference at $\pm5$~mV/\AA\ gives 0.043~$e$\AA. Several optical modes outside
the groups of the main text have dipoles comparable to their fit uncertainties.

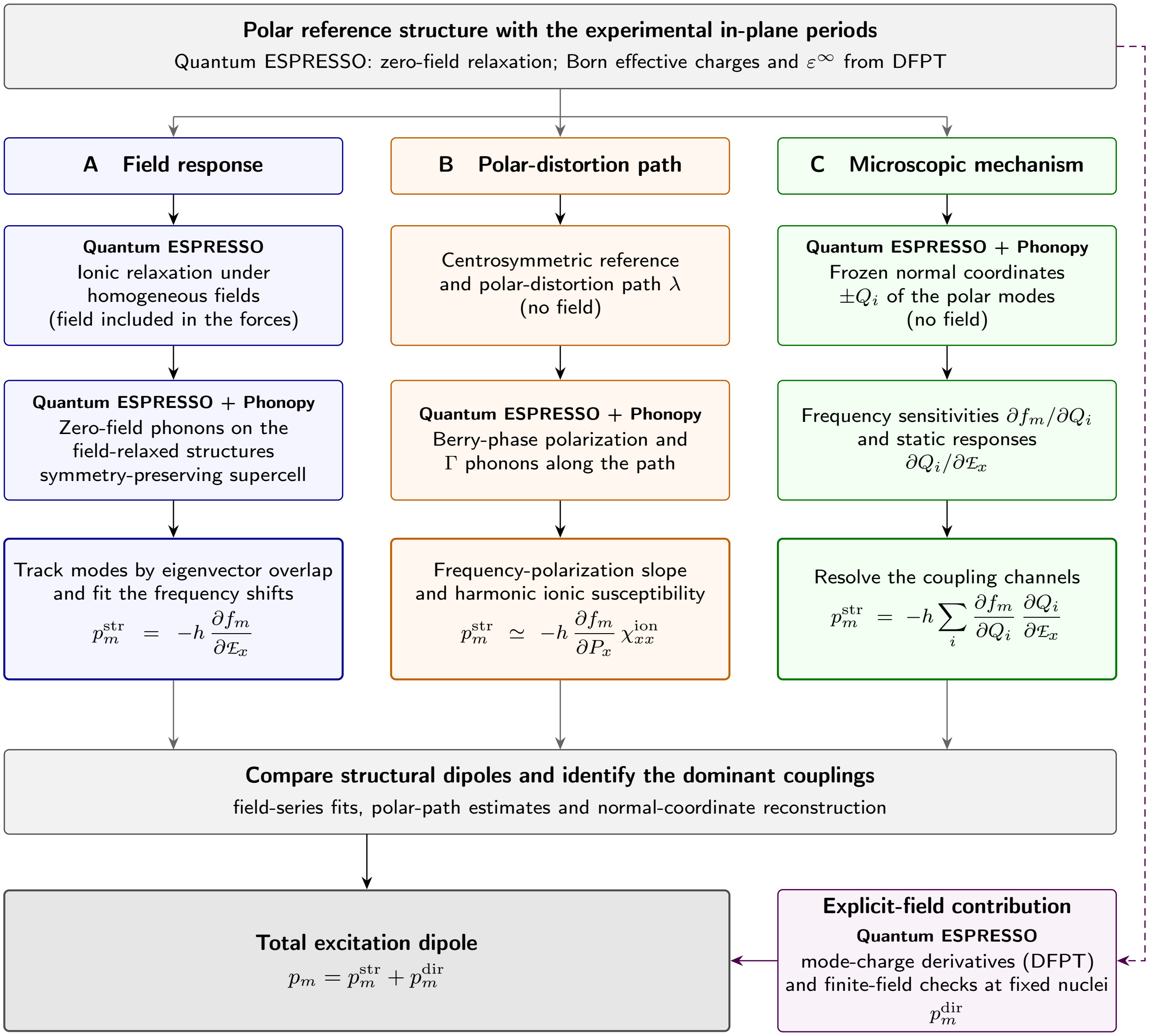
\begin{figure*}[t]
\centering
\begin{tikzpicture}[
  x=1mm,y=1mm,
  font=\sffamily\small,
  >={Stealth[length=1.8mm,width=1.5mm]},
  box/.style={draw,rounded corners=2pt,align=center,inner sep=3pt,
              text width=46mm,line width=0.5pt},
  stp/.style={box,font=\sffamily\footnotesize,minimum height=17mm},
  head/.style={box,minimum height=8mm,font=\sffamily\small\bfseries},
  res/.style={box,font=\sffamily\footnotesize,minimum height=20mm,line width=0.8pt},
  cA/.style={draw=blue!55!black,fill=blue!4},
  cB/.style={draw=orange!75!black,fill=orange!6},
  cC/.style={draw=green!45!black,fill=green!5},
  cD/.style={draw=violet!60!black,fill=violet!5},
  graybox/.style={box,draw=black!70,fill=black!5},
  ar/.style={->,line width=0.5pt},
]
\def\xA{0}\def\xB{55}\def\xC{110}

\node[graybox,text width=156mm,minimum height=12mm] (ref) at (\xB,0)
  {\textbf{Polar reference structure with the experimental in-plane periods}\\[2pt]
   \footnotesize \mbox{Quantum ESPRESSO: zero-field relaxation; Born effective charges and $\varepsilon^\infty$ from DFPT}};
\draw[line width=0.5pt,black!60] (ref.south) -- (\xB,-10);
\draw[line width=0.5pt,black!60] (\xA,-10) -- (\xC,-10);

\node[head,cA] (hA) at (\xA,-17) {A\quad Field response};
\node[head,cB] (hB) at (\xB,-17) {B\quad Polar-distortion path};
\node[head,cC] (hC) at (\xC,-17) {C\quad Microscopic mechanism};
\foreach \x/\h in {\xA/hA,\xB/hB,\xC/hC} \draw[ar,black!60] (\x,-10) -- (\h.north);

\node[stp,cA] (a1) at (\xA,-34)
  {{\sffamily\scriptsize\bfseries Quantum ESPRESSO}\\[1pt]
   Ionic relaxation under\\ homogeneous fields\\ (field included in the forces)};
\node[stp,cA] (a2) at (\xA,-56)
  {{\sffamily\scriptsize\bfseries Quantum ESPRESSO + Phonopy}\\[1pt]
   Zero-field phonons on the\\ field-relaxed structures\\ symmetry-preserving supercell};
\node[res,cA] (a3) at (\xA,-80)
  {Track modes by eigenvector overlap\\ and fit the frequency shifts\\[2pt]
   $\displaystyle p_m^{\rm str}=-h\,\frac{\partial f_m}{\partial\Ef_x}$};

\node[stp,cB] (b1) at (\xB,-34)
  {Centrosymmetric reference\\ and polar-distortion path $\lambda$\\ (no field)};
\node[stp,cB] (b2) at (\xB,-56)
  {{\sffamily\scriptsize\bfseries Quantum ESPRESSO + Phonopy}\\[1pt]
   Berry-phase polarization and\\ $\Gamma$ phonons along the path};
\node[res,cB] (b3) at (\xB,-80)
  {Frequency-polarization slope\\ and harmonic ionic susceptibility\\[2pt]
   $\displaystyle p_m^{\rm str}\simeq-h\,\frac{\partial f_m}{\partial P_x}\,\chi^{\rm ion}_{xx}$};

\node[stp,cC] (c1) at (\xC,-34)
  {{\sffamily\scriptsize\bfseries Quantum ESPRESSO + Phonopy}\\[1pt]
   Frozen normal coordinates\\ $\pm Q_i$ of the polar modes\\ (no field)};
\node[stp,cC] (c2) at (\xC,-56)
  {Frequency sensitivities $\partial f_m/\partial Q_i$\\ and static responses\\ $\partial Q_i/\partial\Ef_x$};
\node[res,cC] (c3) at (\xC,-80)
  {Resolve the coupling channels\\[2pt]
   $\displaystyle p_m^{\rm str}=-h\sum_i\frac{\partial f_m}{\partial Q_i}\,
   \frac{\partial Q_i}{\partial\Ef_x}$};

\foreach \i/\j in {hA/a1,a1/a2,a2/a3,hB/b1,b1/b2,b2/b3,hC/c1,c1/c2,c2/c3}
  \draw[ar] (\i.south) -- (\j.north);

\node[graybox,text width=156mm,minimum height=12mm] (cmp) at (\xB,-106)
  {\textbf{Compare structural dipoles and identify the dominant couplings}\\[2pt]
   \footnotesize \mbox{field-series fits, polar-path estimates and normal-coordinate reconstruction}};
\foreach \i/\x in {a3/\xA,b3/\xB,c3/\xC} \draw[ar,black!60] (\i.south) -- (\x,-100);

\node[box,cD,font=\sffamily\footnotesize,minimum height=20mm] (dir) at (\xC,-130)
  {\textbf{\small Explicit-field contribution}\\[2pt]
   {\sffamily\scriptsize\bfseries Quantum ESPRESSO}\\[1pt]
   mode-charge derivatives (DFPT)\\ and finite-field checks at fixed nuclei\\[2pt]
   $p_m^{\rm dir}$};
\draw[ar,violet!60!black,densely dashed] (ref.east) -- ++(4,0) |- (dir.east);

\node[graybox,text width=101mm,minimum height=20mm,fill=black!10,line width=0.8pt] (tot) at (27.5,-130)
  {\textbf{Total excitation dipole}\\[3pt]
   \mbox{$p_m=p_m^{\rm str}+p_m^{\rm dir}$}};
\draw[ar] (27.5,-112) -- (tot.north);
\draw[ar,violet!60!black] (dir.west) -- (tot.east);
\end{tikzpicture}
\caption{\textbf{Computational workflow for excitation dipoles in a ferroelectric.}
Route A relaxes the ions under homogeneous fields and computes zero-field phonons of
the field-relaxed structures in a symmetry-preserving supercell. Routes B and C use
no field: B combines the frequency-polarization slope along a polar path with the
harmonic ionic susceptibility, and C combines frozen-coordinate frequency
sensitivities with static responses, which resolves the coupling channels. The
explicit-field term is evaluated at fixed nuclei and added to the structural dipole.}
\label{fig:sm:workflow}
\end{figure*}

Two field-free routes check the field series (Fig.~\ref{fig:sm:workflow} and
Table~\ref{tab:routes}). Route B combines the slope of each frequency along the polar
path with the harmonic ionic susceptibility
$\chi^{\mathrm{ion}}_{xx}=\partial P_x^{\mathrm{ion}}/\partial\Ef_x=V^{-1}\sum_i\mathcal Z_{i,x}^2/\omega_i^2$,
0.1242~$\mu$C\,cm$^{-2}$ per mV/\AA, which agrees within 0.4\% with the 0.1237
obtained from the field-relaxed displacements. Its dipoles lie 4--9\% above the
field-series values because the polar path weights each coordinate by its share of the
spontaneous distortion, whereas a field weights it by $\mathcal Z_{i,x}/\omega_i^2$, so
the two directions in configuration space differ. Route C, the
normal-coordinate reconstruction of Sec.~\ref{sm:anharmonic}, reproduces route A
within 6\%. The workflow applies to other ferroelectrics with a suitable polar
reference.

\begin{table}[tb]
\caption{Structural dipoles ($e$\AA) of four modes from the three routes of
Fig.~\ref{fig:sm:workflow}. A: field-series fits with their standard errors. B:
polar-path slopes with the zero-field harmonic ionic susceptibility. C:
normal-coordinate reconstruction with harmonic static responses. Routes B and C
involve no fit and carry no statistical error; B lies 4--9\% above A, and C agrees
with A within 6\%, within 0.1\% for the Nb-O modes.}
\label{tab:routes}
\begin{ruledtabular}
\begin{tabular}{lccc}
Mode (THz) & Route A & Route B & Route C \\
\hline
2.769 (ferron)   & $0.0424\pm0.0037$ & 0.0451 & 0.0435 \\
2.798 (partner)  & $0.0396\pm0.0005$ & 0.0431 & 0.0419 \\
14.038 (Nb-O, B) & $0.4051\pm0.0011$ & 0.4212 & 0.4056 \\
14.140 (Nb-O, A) & $0.4080\pm0.0053$ & 0.4235 & 0.4083 \\
\end{tabular}
\end{ruledtabular}
\end{table}

\section{Microscopic decomposition, explicit-field term and polar path}
\label{sm:anharmonic}\label{sm:direct}\label{sm:path}

In the normal coordinates of the zero-field structure,
\begin{equation}
U=U_0+\tfrac12\sum_i\omega_i^2Q_i^2+\tfrac16\sum_{ijk}\Phi_{ijk}Q_iQ_jQ_k,\qquad
\mu_x=\mu_{0,x}+\sum_i\mathcal Z_{i,x}Q_i+\tfrac12\sum_{ij}\beta_{ij,x}Q_iQ_j .
\end{equation}
To first order in the field, the minimum of $U-\Ef_x\mu_x$ lies at
$\bar Q_i=\mathcal Z_{i,x}\Ef_x/\omega_i^2$, where the curvature along $m$ is
$\omega_m^2+\sum_i\Phi_{mmi}\bar Q_i-\beta_{mm,x}\Ef_x$; differentiation gives
Eq.~\eqref{eq:pdecomp} with $\beta_{mm,x}=\partial\mathcal Z_{m,x}/\partial Q_m$. Only
A modes ($\mathcal Z_{i,x}\neq0$) enter the sum. We select the five with the largest
$|\mathcal Z_{i,x}|/\omega_i^2$ (1.78, 2.77, 2.99, 4.20 and 14.14~THz) and compute the
$\Gamma$ frequencies of the eight-atom cell at
$\mathbf R_0\pm Q_i\mathbf e_i/\sqrt M$, with a largest displacement of 0.02~\AA\ and
$C_2$ preserved, assigned through Eq.~\eqref{eq:overlap}. Then
\begin{equation}
g_{mi}\simeq
\frac{\operatorname{sgn}(f_m^+)(f_m^+)^2-\operatorname{sgn}(f_m^-)(f_m^-)^2}{2Q_i},
\qquad
p_{m,x}^{\mathrm{str}}\simeq-h\sum_{i\in\mathrm{sel}}
\frac{g_{mi}}{2f_m}\frac{dQ_i}{d\Ef_x},
\end{equation}
with $g_{mi}=\Phi_{mmi}/(2\pi)^2$, $Q_i$ in \AA\,amu$^{1/2}$ and $dQ_i/d\Ef_x$ taken both from
$\mathcal Z_{i,x}/\omega_i^2$ and from the projections of the field-relaxed structures
(center-of-mass translation removed). The fraction
$\sum_{i\in\mathrm{sel}}(dQ_i/d\Ef_x)^2/\sum_i(dQ_i/d\Ef_x)^2$, the share of the induced
distortion carried by the selected modes, is 99.7\%. Route C in
Table~\ref{tab:routes} uses the harmonic responses and Fig.~\ref{fig:mechanism}c the
projections; the two reconstructions differ by less than 0.5\%.

The explicit-field term is
$p_{m,x}^{\mathrm{dir}}=(\hbar/2\omega_m)\,\partial\mathcal Z_{m,x}/\partial Q_m$,
because $-\Ef_x\mu_x$ changes the curvature along $m$ by
$-\Ef_x\partial\mathcal Z_{m,x}/\partial Q_m$ at fixed nuclei. We evaluate it in two
ways: from DFPT Born tensors at $\pm Q_m$ (largest displacement 0.02~\AA) for the
2.77, 14.04 and 14.14~THz modes, with the reference eigenvector fixed; and from the
$\Gamma$ force constants of the eight-atom cell on the structures relaxed at
$\pm2$~mV/\AA, computed with the field off and on for each of the 24 displacements,
so that $p_m^{\mathrm{on}}-p_m^{\mathrm{off}}$, with
$p_m^s=-h[f_m^s(+\Delta)-f_m^s(-\Delta)]/2\Delta$ and $\Delta=2$~mV/\AA, gives the
direct term in the same cell and field step. Periodic displacements in the eight-atom
cell give the analytic TO frequencies at $\Gamma$, without a non-analytic term. The
two routes give 0.0070 and 0.0069~$e$\AA\ for the ferron, 0.0562 and 0.0556~$e$\AA\
for the 14.04~THz mode and 0.0561 and 0.0553~$e$\AA\ for the 14.14~THz mode; the
field route also gives 0.0072~$e$\AA\ for the partner, allowed by symmetry because
$\partial\mathcal Z_{m,x}/\partial Q_m$ transforms as $B\otimes B=A$. This check is local in field and does
not extend through the zone, so the zone-resolved results contain the structural part
only.

The centrosymmetric reference of Eq.~\eqref{eq:polar_path} is constructed, not
relaxed. spglib finds only $C2$ for $\mathbf R_{\mathrm{FE}}$ up to 0.3~\AA. Shifting
both Nb atoms by $+0.1229$~\AA\ along $x$ centers them between their O neighbors and
gives $C2/m$ at 0.1~\AA; averaging each site over its orbit then yields
$\mathbf R_{\mathrm{CS}}$, exactly $C2/m$ at $10^{-5}$~\AA, on the lattice of
$\mathbf R_{\mathrm{FE}}$. Its imaginary frequencies serve to follow the branches and
are not frequencies of an equilibrium paraelectric phase: the polar and antipolar modes
lie at $-4.96$ and $-4.82$~THz in this reference, whereas the relaxed eight-atom $C2/m$
phase of Ref.~\cite{Dansou2026} gives $-1.09$ and $-0.70$~THz. The distortion lies along
$x$, with $u_x(\mathrm{Nb})=-0.137$~\AA, $u_x(\mathrm I)=+0.005$ to $+0.025$~\AA\ and
$u_x(\mathrm O)=-0.014$~\AA, and with the Born charges of $\mathbf R_{\mathrm{FE}}$ it
gives the linear estimate $P_s^{\mathrm{lin}}\simeq-15.2~\mu$C/cm$^2$, which identifies
the Berry-phase branch. The path
uses $\lambda=0$, 0.25, 0.50, 0.75, 0.90, 0.95, 1.00, 1.05 and 1.10, with Berry phases
at $\lambda\le1$ in steps of 0.25 followed by continuity,
$P_s=P_x(1)-P_x(0)=-17.64~\mu$C/cm$^2$ and the interpolation
$P_x-P_x(0)=c_1\lambda+c_3\lambda^3$, with $c_1=-19.10$ and
$c_3=+1.45~\mu$C/cm$^2$. Unstable modes appear as
$-\sqrt{|\omega^2|}/2\pi$; inversion makes the spectra even in $\lambda$.

\section{Infrared response, electroreflectance and directional dipole}
\label{sm:optics}

Equation~\eqref{eq:thz_dielectric} uses all stable analytic $\Gamma$ modes and
$S_{m,x}=|\mathcal Z_{m,x}|^2/(\varepsilon_0V\omega_m^2)$. The harmonic calculation
does not determine the damping, so we take $\gamma=0.10$~THz and test values between
0.04 and 1.00~THz. With $d_m=f_m^2-f^2-i\gamma f$, the full width at half maximum of
each resonance in $f$ equals $\gamma$. The reflectance
$R_x=|(\sqrt{\varepsilon_{xx}}-1)/(\sqrt{\varepsilon_{xx}}+1)|^2$ assumes light
polarized along $x$ at normal incidence from vacuum onto an optically thick crystal,
the passive square-root branch, $x$ decoupled from the other tensor components and
no back-surface interference. With $n=\sqrt{\varepsilon_{xx}}$, $r=(n-1)/(n+1)$ and
primes for zero-field derivatives from the fits,
\begin{equation}
\varepsilon'_{xx}=(\varepsilon^\infty_{xx})'+\sum_m\left[\frac{A'_m}{d_m}-\frac{2A_mf_mf'_m}{d_m^2}\right],\qquad
G_x(f)=2\operatorname{Re}\left[r^*\frac{\varepsilon'_{xx}}{n(n+1)^2}\right],
\end{equation}
which agrees with central differences of $R_x$ at fixed damping. All derivatives
refer to structures relaxed at fixed strain (Sec.~\ref{sm:mechanical}). For the two
domains in a common field,
$R_{+P}(f,\Ef)-R_{-P}(f,\Ef)=R_{-P}(f,-\Ef)-R_{-P}(f,\Ef)$.

In Fig.~\ref{fig:thz}b the TO marker sits at 2.769~THz and the zero of the undamped
multimode $\varepsilon_{xx}$ that closes the band at 3.089~THz; the weak oscillator
at 2.985~THz adds a narrow pole-zero pair just below 2.99~THz. Near the longitudinal
zero, the other modes and the electronic background bring the minimum of the full
response to $-0.9$ percentage points per 100~kV\,cm$^{-1}$. The value
$\gamma=0.10$~THz is about 3.5 times the emission linewidth of
28~GHz~\cite{Zhang2026}, which corresponds to $Q=f/\Delta f\approx110$ at 3.12~THz.
It is conservative with respect to the homogeneous width, but the damping of the
linear response can exceed it through inhomogeneous broadening within the probe spot.
A joint fit of $R_x$ and $G_x$ with independent derivatives of frequency, weight and
damping separates these contributions; a field-dependent damping, allowed by the polar
symmetry and absent from our model, produces a line shape similar to that of a weight
change.

The projected dipole of Fig.~\ref{fig:thz}d,
\begin{equation}
 p_F^{\mathrm{str}}(\mathbf q)=\sum_m w_m(\mathbf q)\,p_{\mathbf qm,x}^{\mathrm{str}},
 \qquad
 w_m(\mathbf q)=\left|\langle e_{\mathbf qm}|e_{\Gamma F}\rangle\right|^2,
 \label{eq:ferron_projected_dipole}
\end{equation}
weights each branch by its overlap with the zero-field ferron eigenvector at $\Gamma$;
it is a character-weighted average, not the dipole of a single quasiparticle. Along
$\Gamma$-Y and $\Gamma$-Z, both perpendicular to the polar axis, it stays between
0.028 and 0.042~$e$\AA\ and reaches 0.035 and 0.031~$e$\AA\ at Y and Z. Along
$\Gamma$-X, at $15^\circ$ from the polar axis, it starts from a directional limit of
0.006~$e$\AA, changes sign at about 15\% of the path and reaches $-0.014$~$e$\AA, as
the soft-mode character spreads into the branches between 6 and 10~THz with negative
dipoles. Because this quantity and the front velocity of Fig.~\ref{fig:propagation}
average over branches, they need not obey the single-branch identity
$\partial v_{g,x}/\partial\Ef_x=-\hbar^{-1}\partial p_{\mathbf qm,x}/\partial q_x$
individually.

\begin{figure*}[t]
\centering
\includegraphics[width=\textwidth]{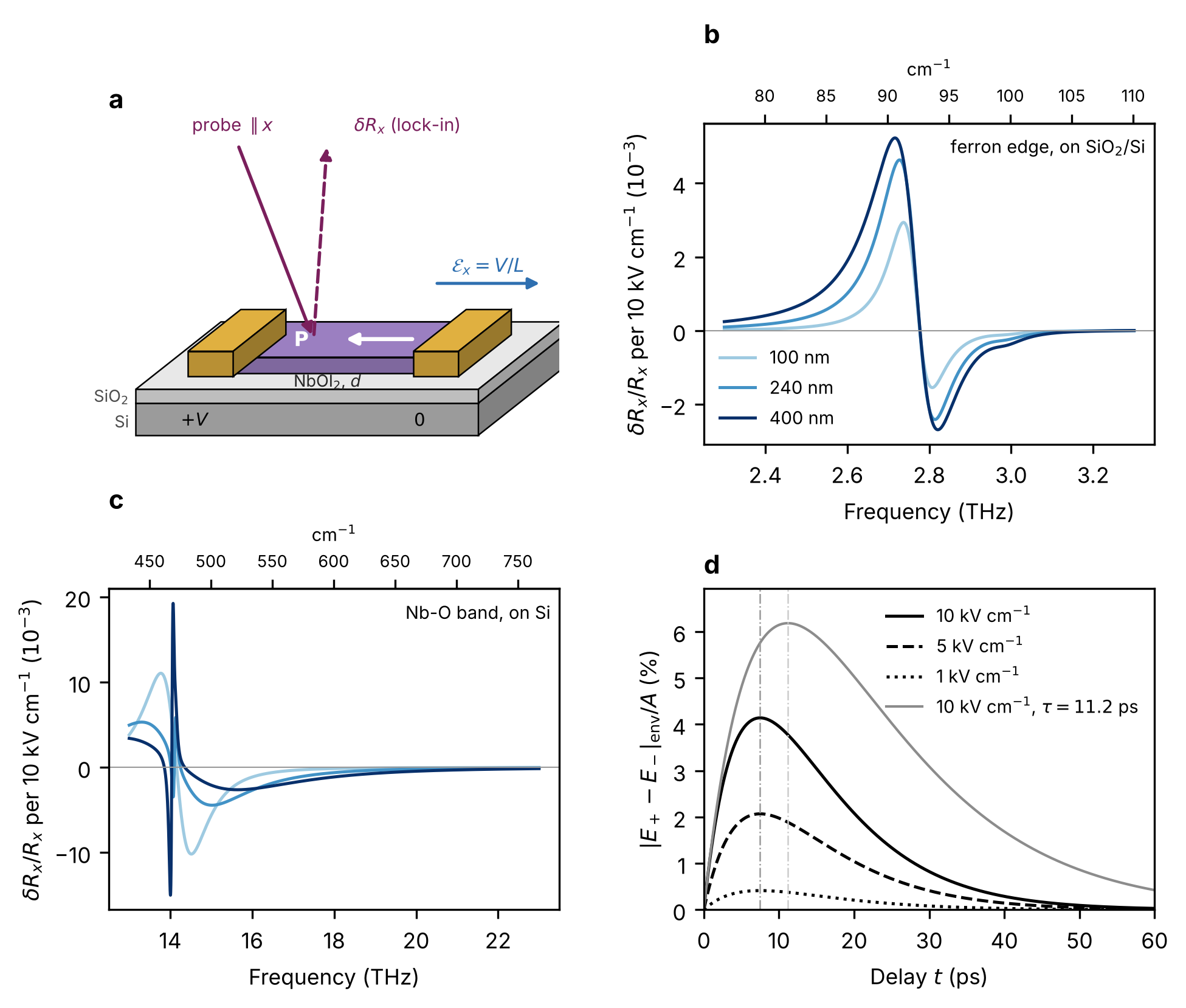}
\caption{\textbf{Predicted signals for thin flakes at fixed strain.}
\textbf{a}, Geometry: a flake of thickness $d$ on a substrate with in-plane
electrodes; field-modulated reflectance is detected with light polarized along $x$
at normal incidence. The substrate is 285~nm of SiO$_2$ on Si in \textbf{b} and
high-resistivity Si in \textbf{c}.
\textbf{b}, Relative electroreflectance $\delta R_x/R_x$ per 10~kV\,cm$^{-1}$ near the
ferron edge for $d=100$, 240 and 400~nm.
\textbf{c}, Same in the Nb-O band, where SiO$_2$ has its own phonons.
\textbf{d}, Envelope of the field-modulated emission,
$|E_+-E_-|/A=4\pi|\delta f|\,t\,e^{-t/\tau}$, for fields of 1, 5 and
10~kV\,cm$^{-1}$ with $\tau=7.5$~ps (black) and for 10~kV\,cm$^{-1}$ with
$\tau=11.2$~ps, the amplitude decay that corresponds to $Q\approx110$ (gray),
including the direct term ($|\delta f|=1.19$~GHz per 10~kV\,cm$^{-1}$). The
difference signal lies in quadrature with the emission and peaks at $t=\tau$
(dash-dotted lines). Fields above about 1~kV\,cm$^{-1}$ exceed the coercive field
under illumination~\cite{Hao2025} and apply only if the pump leaves the domain stable.
Panels \textbf{b} and \textbf{c} use $\gamma=0.10$~THz and the structural response,
without the direct term, which would raise the ferron and Nb-O frequency shifts by
about 17 and 14\% relative to their structural parts. All panels refer to the domain
with $P_x<0$ and to a lattice at fixed strain; the opposite domain gives the same
magnitudes with opposite sign, and a quasistatic field adds the strain term of
Sec.~\ref{sm:mechanical}.}
\label{fig:prediction}
\end{figure*}

For flakes, we replace the semi-infinite Fresnel formula by the transfer matrix of
vacuum, the NbOI$_2$ layer of thickness $d$ with $\varepsilon_{xx}(f,\Ef_x)$, 285~nm of
SiO$_2$ ($\varepsilon=3.9$) and semi-infinite Si ($\varepsilon=11.7$), at normal
incidence, and take $\partial R_x/\partial\Ef_x$ by central differences; for a
semi-infinite crystal this reproduces $G_x$ within $10^{-11}$. In the Nb-O window we
omit the SiO$_2$ layer, whose own phonons lie in that range, and place the flake on
high-resistivity Si. At the ferron edge and for $\gamma=0.10$~THz, $\delta R_x/R_x$
per 10~kV\,cm$^{-1}$ reaches $2.9$, $4.6$ and $5.2\times10^{-3}$ for $d=100$, 240 and
400~nm (Fig.~\ref{fig:prediction}b); for comparison, a thick crystal changes its
absolute reflectance by 2.2 percentage points per 100~kV\,cm$^{-1}$. With
$\gamma=0.50$~THz the absolute change of the flakes drops to 0.09--0.33 points per
100~kV\,cm$^{-1}$. In the Nb-O band, $\delta R_x/R_x$ reaches $1.1$, $0.6$ and
$1.9\times10^{-2}$ per 10~kV\,cm$^{-1}$ for the same thicknesses
(Fig.~\ref{fig:prediction}c), and with $\gamma=0.50$~THz the absolute change remains
2--4 points per 100~kV\,cm$^{-1}$. The nonmonotonic thickness dependence reflects
interference within the flake, so the ratio between the two bands depends on
thickness and damping. The difference signal of Fig.~\ref{fig:prediction}d assumes a
frequency shift that stays constant during the emission, which holds for a static
field that leaves the domain stable, and neglects field-induced changes of the
emission amplitude, which appear in phase with the emission.

\section{Mechanical boundary conditions}
\label{sm:mechanical}

All structures in this work relax the ions at fixed lattice vectors, so the dipoles
and the optical response refer to a lattice at fixed strain. A free crystal also
deforms through the converse piezoelectric effect, which adds a strain term with the
same parity in field and domain as the dipole. At zero stress,
\begin{equation}
 \left.\frac{df_m}{d\Ef_x}\right|_{\sigma=0}
 =\left.\frac{\partial f_m}{\partial\Ef_x}\right|_{\varepsilon}
 +\sum_j\frac{\partial f_m}{\partial\varepsilon_j}\,d_{x,j},
 \qquad d_{x,j}=\sum_k e_{x,k}s_{kj},
 \label{sm:eq:stressfree}
\end{equation}
built from the proper piezoelectric tensor~\cite{Vanderbilt2000} and the compliance
$s=C^{-1}$, both with relaxed ions. For the $C_2$ point group with the twofold axis
along $x$, a field $\Ef_x$ induces the normal strains $\varepsilon_{xx}$,
$\varepsilon_{yy}$, $\varepsilon_{zz}$ and the shear $\varepsilon_{yz}$.

We compute the longitudinal part of this term. Two cells with
$\varepsilon_{xx}=\pm0.5\%$ scale the $x$ components of $\mathbf a_1$, $\mathbf a_2$ and
$\mathbf a_3$ and keep the other components of Eq.~\eqref{sm:eq:lattice}. In each cell we
relax the ions with the settings of Table~\ref{tab:params}, compute the $\Gamma$
frequencies of the eight-atom cell from 24 paired displacements, assigned to the
zero-field modes through Eq.~\eqref{eq:overlap} with overlaps of at least 0.95, and
evaluate the stress and the Berry-phase polarization. Central differences between the
two cells give the results below.

The stresses give $C_{11}=109.5$, $C_{21}=9.4$ and $C_{31}=6.9$~GPa with relaxed ions.
The fixed experimental cell carries a residual stress of $-0.83$~GPa along $x$, which
cancels in the difference. Because $C_{21}$ and $C_{31}$ are small, $C_{11}$ is
comparable to the Young's modulus of 97~GPa measured along the polar
axis~\cite{Cui2023}. The polarization gives $e_{11}=-5.07$~C\,m$^{-2}$; for this
component the proper and improper coefficients coincide~\cite{Vanderbilt2000}, and the
phase along $\mathbf b_3$ stays an integer multiple of the quantum, as $C_2$ requires.
A tension of 1\% thus raises $|P_x|$ by 29\%, close to the 27\% increase of the Nb-O
bond asymmetry computed for the same strain in Ref.~\cite{Cui2025}. The ratio
$e_{11}/C_{11}=-46$~pm\,V$^{-1}$, an estimate of $d_{11}$ that neglects the transverse
couplings, agrees with the computed 42~pm\,V$^{-1}$ of Ref.~\cite{Wu2022}, whereas
22~pm\,V$^{-1}$ is measured, with a response that does not depend on thickness.

\begin{table}[tb]
\caption{Strain derivatives at analytic $\Gamma$ from $\varepsilon_{xx}=\pm0.5\%$ with
relaxed ions, and shifts per 100~kV\,cm$^{-1}$ (GHz) for the $P_x<0$ domain and a field
opposing the polarization. The strain term is
$(\partial f/\partial\varepsilon_{xx})\,d_{11}\Ef_x$ with $d_{11}=-22$ and
$-42$~pm\,V$^{-1}$; the fixed-strain shift is $-p^{\mathrm{tot}}\Ef_x/h$ from
Table~\ref{tab:dipoles}.}
\label{tab:strain}
\begin{ruledtabular}
\begin{tabular}{lcccc}
Mode & $f$ (THz) & $\partial f/\partial\varepsilon_{xx}$ (THz) & Strain term & Fixed strain \\
\hline
Ferron (A)          & 2.769  & $+27.0$  & $-5.9$, $-11.3$ & $-11.9$ \\
Partner (B)         & 2.798  & $+25.1$  & $-5.5$, $-10.5$ & $-11.4$ \\
Nb-O stretching (B) & 14.038 & $+218.1$ & $-48$, $-92$    & $-111.5$ \\
Nb-O stretching (A) & 14.140 & $+222.7$ & $-49$, $-94$    & $-112.2$ \\
\end{tabular}
\end{ruledtabular}
\end{table}

All four modes harden under tension (Table~\ref{tab:strain}). Because $d_{11}<0$ for
$P_x<0$, a field opposing the polarization contracts the polar axis and softens them,
with the sign of the fixed-strain shift. For $|d_{11}|=22$ and 42~pm\,V$^{-1}$, the
strain term adds 50 and 96\% to the ferron shift and 44 and 83\% to those of the Nb-O
modes. The Nb-O derivatives exceed that of the ferron by a factor of 8.1--8.2, close to
the ratio of 9.6 between the structural dipoles, consistent with strain and field
acting on the frequencies through the same Nb-O channel. These estimates keep only
$\varepsilon_{xx}$: the field also induces $\varepsilon_{yy}$, $\varepsilon_{zz}$ and
$\varepsilon_{yz}$, which enter Eq.~\eqref{sm:eq:stressfree} with derivatives that we
do not compute, so the derivatives of Table~\ref{tab:strain} define an effective
longitudinal sensitivity.

Raman measurements give $+16$ and $-10$~cm$^{-1}$ per percent of uniaxial strain along
and perpendicular to the polar axis, and $+43$~cm$^{-1}$ per percent of biaxial strain,
for the longitudinal Nb-O mode at 603~cm$^{-1}$~\cite{Cui2025}. Our transverse
derivatives correspond to $+73$ and $+74$~cm$^{-1}$ per percent. The measured slopes
refer to the nominal strain of the polymer substrate, which the authors note is
transferred incompletely and whose effect decreases with flake thickness, and they
include the transverse relaxation of a uniaxially stressed flake, whereas our cells
keep $\varepsilon_{yy}=\varepsilon_{zz}=0$. The measured value is therefore a lower
bound, and the comparison does not test the difference between the strain derivatives
of the longitudinal and transverse branches, which we do not compute. A device lies
between the fixed-strain shift and 1.4--2.0 times that value, depending on its
mechanical boundary conditions.

The strain follows the field only below the mechanical resonances of the flake. For
an extensional mode of a free flake of length $L$, $f_1\simeq v/2L$ with
$v=\sqrt{Y/\rho}$. The in-plane Young's moduli measured by nanoindentation are
97~GPa along the polar axis and 51~GPa perpendicular to it~\cite{Cui2023}, and the experimental cell of Ref.~\cite{ZhangZ2024}, with periods of 3.92, 7.52 and
15.18~\AA, an angle of $105.5^\circ$ and four formula units, gives $\rho\approx5.6$~g\,cm$^{-3}$. Hence
$v\approx4.2$ and 3.0~km\,s$^{-1}$, and $f_1\approx105$~MHz for $L=20~\mu$m along the
polar axis, which sets $\varepsilon_{xx}$, and 75~MHz along the perpendicular in-plane
direction, scaling as $1/L$. A field modulated well above $f_1$ and away from the
extensional overtones and flexural modes probes the response at fixed
strain through the inertia of the lattice, whereas a quasistatic field probes the
stress-free response of a suspended flake. A flake bonded to a stiff substrate is
partly clamped at all frequencies, and its response lies between the two limits.

A measurement of the dipole applies fields of both signs to a prepoled domain and
keeps four fields apart: the switching field of about 100~kV\,cm$^{-1}$ in
Ref.~\cite{Zhang2026}; the coercive field of two-terminal flakes, about
1~kV\,cm$^{-1}$ under illumination and roughly ten times larger in the
dark~\cite{Hao2025}; the field applied during the acquisition; and the field of the
calculation, which only fixes the linear slope. Coherent emission requires an optical
pump and operates near the illuminated limit, so fields near 10~kV\,cm$^{-1}$ require a
pump that leaves the coercive field near its dark value or bias pulses shorter than the
switching time, whereas terahertz and far-infrared
probes, far below the gap, operate near the dark one. Polarization-resolved
second-harmonic generation before and after each acquisition checks the domain state,
provided its spatial resolution matches the probed area.

\section{Wavepacket propagation, slab modes and field control}
\label{sm:packet}\label{sec:SI_slab}

\begin{figure*}[tb]
\centering
\includegraphics[width=\textwidth]{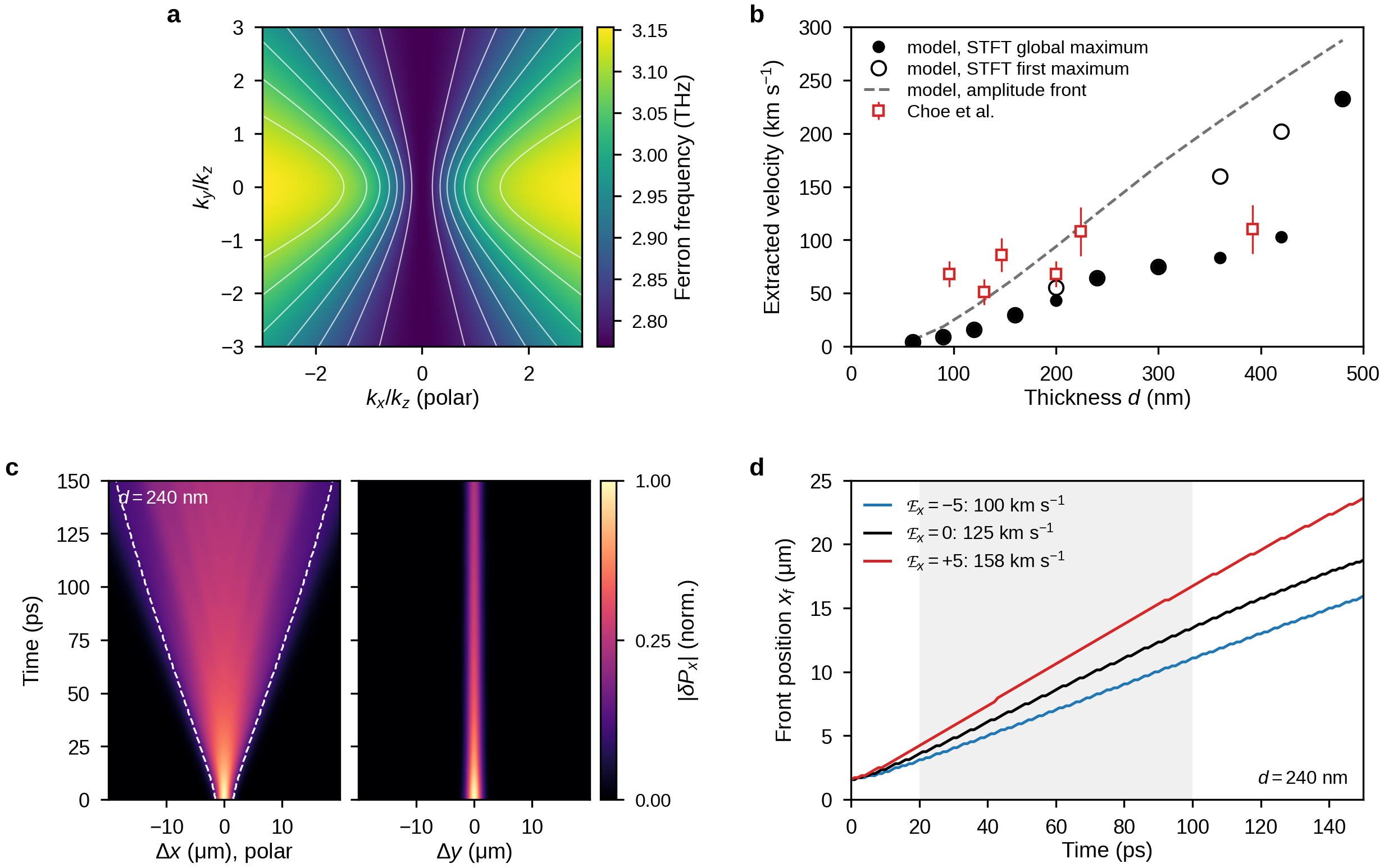}
\caption{\textbf{Electrical control of ferron wavepacket propagation in the bulk
long-wavelength model.}
\textbf{a}, Soft-mode-weighted mean frequency $\bar f(\mathbf k)$ at zero field
as a function of $k_x/k_z$ and $k_y/k_z$; $x$ is the polar axis.
\textbf{b}, Velocities extracted at zero field with $k_z=\pi/d$. Circles give the
inverse slope of the STFT peak delay versus distance at $\Delta x=0$, 2, 4 and
6~$\mu$m, using the global maximum of each trace (filled) or its first maximum
above half the global value (open); the STFT uses a 10~ps Hann window at the
calculated TO frequency. The dashed line gives the velocity of the 5\% amplitude
contour. Open squares show the measurements of Choe et al.~\cite{Choe2026}.
\textbf{c}, Polarization envelope along $x$ and $y$ at zero field for $d=240$~nm,
normalized to its initial maximum. Dashed lines mark the 5\% contour.
\textbf{d}, Position of the positive-$x$ contour at $\Ef_x=-5$, 0 and
$+5$~mV/\AA. Velocities follow from linear fits between 20 and 100~ps (shaded).
All calculations use $\sigma=0.68~\mu$m and the lossless electrostatic bulk
response of the field-relaxed structures at fixed strain; maps and fronts retain
frequencies between 2.5 and 3.3~THz. The synthesis of the packet and the slab
corrections follow in this section.}
\label{fig:propagation}
\end{figure*}

The dipole also depends on the direction of propagation. The ferron-weighted dipole
remains between 0.028 and 0.042~$e$\AA\ for wave vectors perpendicular to the polar
axis, but changes sign along the near-polar $\Gamma$-X direction, where the soft-mode
character spreads into branches with negative dipoles (Fig.~\ref{fig:thz}d and
Sec.~\ref{sm:optics}). A dipole that varies with wave vector implies a
field-dependent dispersion, and hence a field-dependent propagation. We explore this
consequence with a minimal bulk model built from the long-wavelength electrostatic
limit~\cite{GonzeLee1997} of the analytic $\Gamma$ modes of each field-relaxed
structure, in which a flake of thickness $d$ enters through $k_z=\pi/d$, an
approximation to the first standing-wave slab branch near the TO frequency tested at
the end of this section. A Gaussian excitation of the soft-mode coordinate with the
1.6~$\mu$m pump spot of Ref.~\cite{Choe2026} spreads mainly along the polar axis and
barely along $y$ (Fig.~\ref{fig:propagation}a,c), as in experiment~\cite{Choe2026}.

Without any fit to the measurements, the model reproduces the order of magnitude of
the reported velocities and their increase with thickness
(Fig.~\ref{fig:propagation}b). Following the analysis of Ref.~\cite{Choe2026}, the
velocity from the short-time Fourier transform (STFT) increases from 9 to
43~km\,s$^{-1}$ between 90 and 200~nm and reaches 83--103~km\,s$^{-1}$ between 360 and
420~nm, and the packet front gives 19 to 250~km\,s$^{-1}$ over the same range. The
model underestimates the thinnest flakes, and the spread between estimators shows
that the extracted velocity depends on how the arrival is defined. A field along the
polar axis changes the front velocity substantially: at $d=240$~nm the front moves at
about 100, 125 and 158~km\,s$^{-1}$ at $\Ef_x=-5$, 0 and $+5$~mV/\AA, changes of
$-20\%$ and $+26\%$ that are robust to the front definition
(Fig.~\ref{fig:propagation}d). The opposing field, $\Ef_x>0$ for the reference domain,
lowers the TO frequency by 43~GHz and raises its oscillator weight by 27\% while the
longitudinal zero stays nearly fixed, so the band between them widens and its
angular dispersion steepens. Opposing fields well below 100~kV\,cm$^{-1}$ switch the
domain~\cite{Zhang2026,Hao2025}, so the accessible regimes are the linear response,
about 4--5\% per 100~kV\,cm$^{-1}$, and large parallel fields, which slow the front
by 20\% at 500~kV\,cm$^{-1}$. These magnitudes refer to a lattice at fixed strain and
remain conditional on how the pump populates the electrostatic branches of a finite
flake.

In the basis of the analytic $\Gamma$ modes with $f_m>0.05$~THz of each field-relaxed
structure, the long-wavelength electrostatic limit~\cite{GonzeLee1997} gives the
squared-frequency matrix
\begin{equation}
H_{mn}(\mathbf k)=f_m^2\delta_{mn}
+C\frac{(\hat{\mathbf k}\cdot\widetilde{\mathbf Z}_m)(\hat{\mathbf k}\cdot\widetilde{\mathbf Z}_n)}
{\hat{\mathbf k}\cdot\boldsymbol\varepsilon^\infty\cdot\hat{\mathbf k}},
\qquad C=\frac{e^2}{\varepsilon_0 V m_{\mathrm u}(2\pi\times10^{12}\,\mathrm{s}^{-1})^2},
\label{eq:Hq}
\end{equation}
with $\widetilde{\mathbf Z}_m$ from Eq.~\eqref{sm:eq:charge}, frequencies in THz and
$\mathbf k=(k_x,k_y,\pi/d)$ the wave vector of the continuum model, which plays the role
of $\mathbf q$ in the main text. Its eigenvectors
$U_{mj}$ are matched across fields by overlap, and it reproduces the longitudinal
limits along $x$ of the lattice calculation within $5\times10^{-4}$~THz.
Figure~\ref{fig:propagation}a shows the soft-mode-weighted mean
$\bar f(\mathbf k)=\sum_j|U_{sj}|^2f_j$, which is not an individual branch. The packet
starts as a displacement along the soft coordinate $s$ with a Gaussian in-plane
profile of standard deviation $\sigma=0.68~\mu$m, the 1.6~$\mu$m pump spot of
Ref.~\cite{Choe2026} read as a full width at half maximum, and is read out through
the polarization along $x$:
\begin{equation}
\delta P_x(x,t)\propto\sum_{\mathbf k_\parallel}\sum_j
e^{-\sigma^2k_\parallel^2/2}\,U_{sj}\,
\frac{\sum_m\widetilde Z_{m,x}U_{mj}}{\widetilde Z_{s,x}}\,
\Phi(f_j)\,e^{i k_xx-2\pi i(f_j-f_s)t},
\label{sm:eq:packet}
\end{equation}
where $f_s$ is the TO frequency and $\Phi$ a spectral filter. The sum runs over a
periodic box of $120\times40~\mu$m$^2$ ($768\times256$ points, $|k_x|,|k_y|<7/\sigma$);
maps and fronts use $\Phi=1$ between 2.5 and 3.3~THz. The front is the largest $x>0$
at $y=0$ where the envelope exceeds 5\% of its initial maximum, with its velocity
fitted between 20 and 100~ps. The STFT with a Hann window of $T=10$~ps follows exactly
from $\Phi(f_j)=W(f_j-f_s)$, with
$W(\Delta f)=\operatorname{sinc}(\Delta fT)/[1-(\Delta fT)^2]$, at $x=0$, 2, 4 and
6~$\mu$m and delays up to 1000~ps. As in Ref.~\cite{Choe2026}, the arrival is the
global maximum of each trace, at least three arrivals are required, and the velocity
is the inverse slope of delay versus distance. As an alternative, the arrival is the
first maximum above half the global one.

\begin{figure}[t]
\centering
\includegraphics[width=\textwidth]{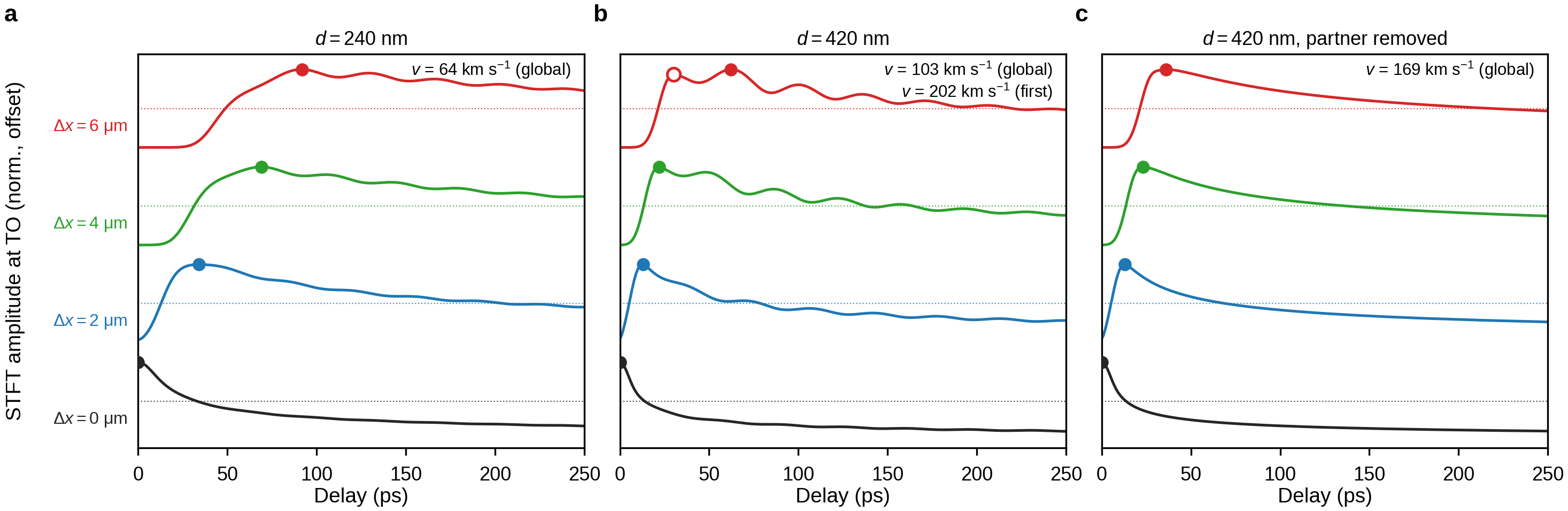}
\caption{\textbf{STFT arrival traces and the role of the soft-mode
partner.}
STFT amplitude at the calculated zero-field TO frequency, evaluated
with a 10~ps Hann window at $\Delta x=0$, 2, 4 and 6~$\mu$m along the
polar axis, with $y=0$. Each trace is normalized to its own maximum
and offset vertically. Dotted lines mark half of each maximum.
Filled circles mark global maxima; open circles mark the first
local maximum that reaches at least half of the global maximum,
where the two selections differ. Arrival times are searched over
0--1000~ps; the plots show the first 250~ps. Reported velocities are
the inverse slopes of linear fits of arrival time versus distance.
\textbf{a}, Full model at $d=240$~nm.
\textbf{b}, Full model at $d=420$~nm.
\textbf{c}, Model at $d=420$~nm with the 2.80~THz partner removed
from the mode basis of Eq.~\eqref{eq:Hq}. Removing this mode
suppresses the oscillatory modulation and makes the two arrival
estimators coincide. All calculations refer to zero field.}
\label{fig:SI_stft}
\end{figure}

With this alternative, the velocity reaches 55~km\,s$^{-1}$ at 200~nm and
160--233~km\,s$^{-1}$ for $d\ge360$~nm, against the values from the global maximum
quoted above, so none of the estimators bounds the measured value. The difference
arises from beating between the ferron and its 2.80~THz partner, with period
$1/(f_{\mathrm{partner}}-f_{\mathrm F})\simeq35.3$~ps (Fig.~\ref{fig:SI_stft}). At
240~nm both estimators give 64~km\,s$^{-1}$, whereas at 420~nm the trace at
$6~\mu$m has two comparable maxima, at 30 and 62~ps, which yield 202 and
103~km\,s$^{-1}$. The partner has no charge along $x$ but a transverse charge
$\widetilde{\mathbf Z}\simeq(0,-0.049,-0.002)~e/\sqrt{\mathrm{amu}}$; removing its $y$
component, or the partner itself, removes the oscillations, whereas removing its $z$
component changes nothing, so the mixing occurs through wave vectors with finite
$k_y$. Doubling the box along $x$ or $y$ leaves all arrivals unchanged within the
1~ps sampling. The global maximum also depends on the 28~GHz ferron-partner
separation, a small difference between two calculated frequencies. Shifting the partner
TO frequency by $\pm10$~GHz changes the global-maximum velocity for $d=360$--420~nm to
72--196~km\,s$^{-1}$, and a separation reduced by 20~GHz makes both estimators coincide
at 144--180~km\,s$^{-1}$. The agreement with the measured velocities in thick flakes is
therefore not quantitative. Because a field also shifts the beating with the partner, it can move the
global maximum between lobes in thicker flakes, so we quantify the field control with
the front rather than with STFT arrivals. For the field control at 240~nm, contour thresholds between 2 and 5\%
and fit windows between 10 and 140~ps give changes of $-15$ to $-22\%$ at
$-5$~mV/\AA\ and $+25$ to $+29\%$ at $+5$~mV/\AA; at $+5$~mV/\AA\ the TO frequency
decreases by 43~GHz, $S_{s,x}$ increases by 31\% and $A_s$ by 27\%, while the longitudinal
zero moves by less than 0.03~THz.

\begin{figure}[t]
\centering
\includegraphics[width=\textwidth]{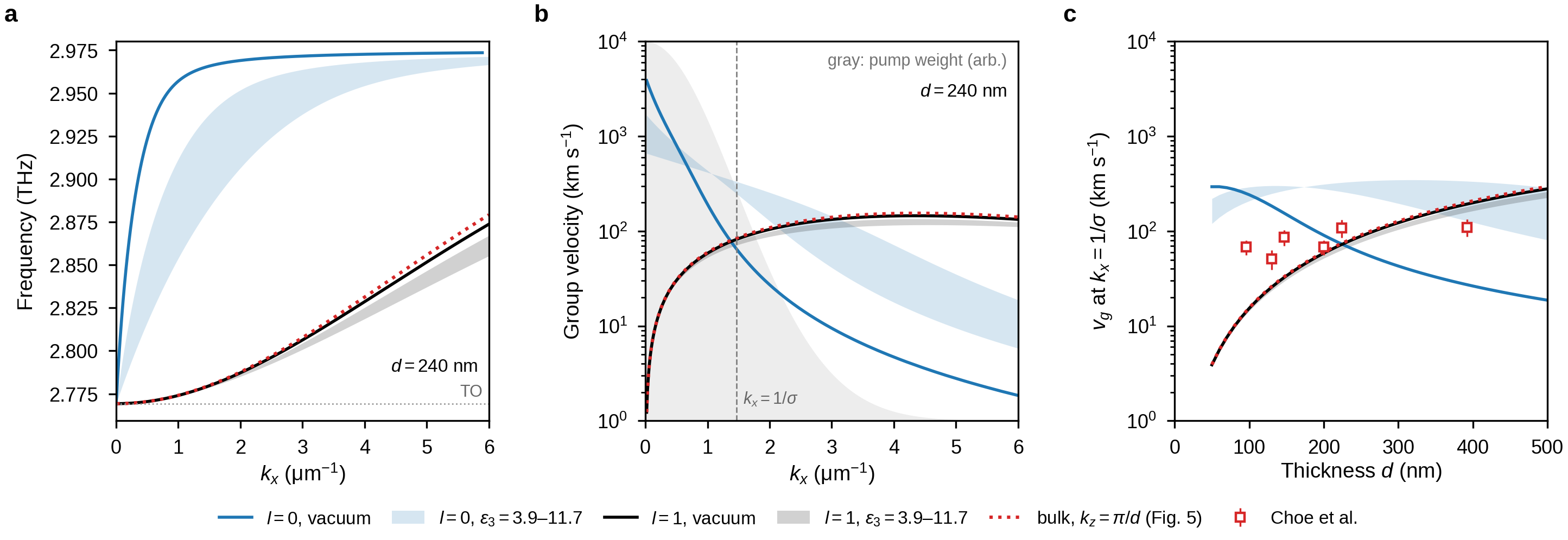}
\caption{\textbf{Electrostatic slab modes and the bulk confinement approximation.}
\textbf{a}, Dispersion of the $l=0$ (blue) and $l=1$ (black) branches at $d=240$~nm
in the first hyperbolic interval above the ferron TO resonance. Lines denote vacuum
on both sides. Shaded bands span the two homogeneous substrate half-space cases
$\varepsilon_3=3.9$ and 11.7, with vacuum above the slab. They do not model an
explicit SiO$_2$/Si bilayer. The red dotted curve gives the bulk prescription
$k_z=\pi/d$; the horizontal dotted line marks the TO frequency.
\textbf{b}, Group velocities $v_g=\partial\omega/\partial k_x$ of the same branches.
Gray shading indicates the Gaussian momentum weighting $\exp(-\sigma^2k_x^2/2)$
schematically on an arbitrary vertical scale, with $\sigma=0.68~\mu$m. The vertical
dashed line marks $k_x=1/\sigma$.
\textbf{c}, Group velocities at that fixed momentum versus thickness. The measured
wavepacket velocities of Choe et al. appear as reference
points~\cite{Choe2026}; the calculated quantities are individual branch velocities
and do not use an arrival-time estimator.
All curves use the zero-field, lossless dielectric response. The small-momentum
region outside the quasistatic regime requires a retarded electromagnetic treatment.}
\label{fig:SI_slab}
\end{figure}

To test $k_z=\pi/d$, we compute the lossless, quasistatic electrostatic modes of a
slab ($z$ normal, $x$ polar, $k_y=0$) with the diagonal $xz$ block of the zero-field
dielectric tensor. For $\varepsilon_x<0<\varepsilon_z$,
$\varepsilon_xk_x^2+\varepsilon_zk_z^2=0$ gives $k_z=rk_x$ with
$r=\sqrt{-\varepsilon_x/\varepsilon_z}$, and the boundary conditions with media
$\varepsilon_1$ and $\varepsilon_3$ give~\cite{Dai2014}
\begin{equation}
k_x^{(l)}(\omega)=\frac{\theta_1+\theta_3+\pi l}{r d},\qquad
\theta_i=\arctan\frac{\varepsilon_i}{\varepsilon_z r},\qquad l=0,1,2,\ldots,
\label{eq:slab}
\end{equation}
which extends the symmetric case of Ref.~\cite{Choe2026}; $l=1$ without boundary
phases recovers $k_z=\pi/d$. The undamped dielectric components include oscillators
with $S_{m\alpha}>10^{-3}$ and cover the first hyperbolic interval above the TO
resonance, from 2.769 to about 2.975~THz; the weak mode at 2.985~THz opens a second
interval, so the comparison does not cover the whole 2.5--3.3~THz window. We take
$\varepsilon_1=1$ and $\varepsilon_3=1$, 3.9 or 11.7 as separate model cases, not as
an explicit SiO$_2$/Si stack. Near the TO resonance the boundary phases are small, and
at $k_x=1/\sigma$ and the experimental thicknesses of 96--392~nm the $l=1$ group
velocity lies 1.3--4.4\% below the bulk value in vacuum, 3.0--10.0\% below for
$\varepsilon_3=3.9$ and 7.4--21.3\% below for $\varepsilon_3=11.7$
(Fig.~\ref{fig:SI_slab}). The $l=0$ branch depends entirely on the boundary phases; in
vacuum its group velocity at $k_x=1/\sigma$ falls from about 242 to 64 and
26~km\,s$^{-1}$ for $d=100$, 240 and 400~nm, while the scaling
$\omega_l(k_x,d)=\Omega_l(k_xd)$ still gives $v_{g,l}=d\,\Omega_l'(k_xd)$. The
excitation weights remain undetermined: the overlap of branch $l$ with a drive uniform
across the thickness scales as $\sin\theta_1+(-1)^l\sin\theta_3$, so in a symmetric
environment odd branches, including $l=1$, couple only through an asymmetric
environment or a nonuniform pump. The comparison therefore supports $k_z=\pi/d$ as a
near-TO approximation to the $l=1$ branch without identifying it as the carrier of
the measured signal. A field also enters the $l=0$ branch through the boundary phases,
via $\varepsilon_x(\Ef_x)$; we do not evaluate this dependence, so the field control
above refers to the $l=1$ approximation, and the small-$k_x$ limits outside the quasistatic regime
require a retarded treatment.

\section{Heat and polarization transport by branch}
\label{sm:transport}

Ferrons were first proposed as carriers of polarization in a temperature
gradient~\cite{Bauer2021,Tang2022}, and this channel has recently been
observed~\cite{Shen2025}. We evaluate the transport coefficients on a shifted $12\times6\times6$ mesh
(432 points) for the seven fields with $|\Ef_x|\le5$~mV/\AA, with branches assigned
by maximum overlap with the zero-field eigenvectors at each wave vector. Group
velocities follow from the dynamical matrix of each field-relaxed structure. In the
Boltzmann equation with a constant relaxation time $\tau$,
\begin{equation}
\frac{\Pi_{xx}}{\tau}=\frac{1}{NV}\sum_{\mathbf qm}p_{\mathbf qm,x}\,v_{\mathbf qm,x}^2\,
\frac{\partial n_{\mathbf qm}}{\partial T},\qquad
\frac{\kappa_{ii}}{\tau}=\frac{1}{NV}\sum_{\mathbf qm}\hbar\omega_{\mathbf qm}\,
v_{\mathbf qm,i}^2\,\frac{\partial n_{\mathbf qm}}{\partial T},
\label{sm:eq:transport}
\end{equation}
where $n$ is the Bose occupation and $p_{\mathbf qm,x}$ the structural dipole of
Eq.~\eqref{eq:structural_dipole}. The ratio $J_P/J_Q=\Pi_{xx}/\kappa_{xx}$ does not depend on a
common $\tau$, but it changes if the lifetimes differ between branches. The field dependence of $\kappa_{ii}$ is evaluated with
$\tau$ fixed and includes only the harmonic changes of frequencies and velocities.
Table~\ref{tab:transport} separates the contributions of frequency windows assigned
at zero field. At 300~K, a field of 100~kV\,cm$^{-1}$ opposing the polarization
changes the harmonic $\kappa_{xx}$, $\kappa_{yy}$ and $\kappa_{zz}$ by $+1.33$,
$+0.72$ and $+1.57\%$, and $\Pi_{xx}/\tau=51.8$~pA\,m$^{-1}$K$^{-1}$ps$^{-1}$ and
$J_P/J_Q=2.6$~$e$\AA\,eV$^{-1}$, independent of $\tau$. The branches at or above
10~THz, derived from the Nb-O stretching modes, contribute
53.7~pA\,m$^{-1}$K$^{-1}$ps$^{-1}$, those between 6 and 10~THz subtract 2.2, and the
ferron window between 2.5 and 3.3~THz adds only 0.5. The Nb-O
branches also account for 1.21 of the 1.33\% change of $\kappa_{xx}$. Because a
constant $\tau$ overweights the optical branches, which carry 69\% of
$\kappa_{xx}/\tau$ in this approximation, these numbers identify the carriers within
the model rather than the absolute magnitude of the current; mode-resolved lifetimes
are required for a quantitative prediction. The Nb-O branches would remain the main
carriers of $\Pi_{xx}$ as long as their lifetime exceeds about 1\% of that of the
ferron window. $\Pi_{xx}$ is evaluated at zero field with the zero-field structural dipoles, without
the direct term; its field dependence is not computed.

\begin{table}[htb]
\caption{Contributions of frequency windows to $\kappa_{xx}/\tau$, to its field
derivative and to $\Pi_{xx}/\tau$ at 300~K, with a constant relaxation time. The
field derivative is given as a percentage of the total zero-field $\kappa_{xx}$ per
100~kV\,cm$^{-1}$.}
\label{tab:transport}
\begin{ruledtabular}
\begin{tabular}{lccc}
Window & Weight in $\kappa_{xx}$ (\%) & $\partial\kappa_{xx}/\partial\Ef_x$ (\%) & $\Pi_{xx}/\tau$ (pA\,m$^{-1}$K$^{-1}$ps$^{-1}$)\\
\hline
Acoustic & 2.1 & $+0.004$ & $-0.10$\\
Optical, $<2.5$~THz & 0.8 & $-0.001$ & $+0.01$\\
Ferron window, 2.5--3.3~THz & 1.1 & $+0.026$ & $+0.49$\\
3.3--6~THz & 13.3 & $+0.075$ & $-0.11$\\
6--10~THz & 14.0 & $+0.016$ & $-2.18$\\
Nb-O, $\ge10$~THz & 68.7 & $+1.205$ & $+53.66$\\
Total & 100 & $+1.33$ & $+51.8$\\
\end{tabular}
\end{ruledtabular}
\end{table}

\end{document}